\documentclass[aip,jcp,amsmath,amssymb,reprint,numeric]{revtex4-1}
\usepackage{graphicx}
\usepackage{float}
\usepackage{needspace}
\usepackage{subfigure}
\usepackage{dcolumn}
\usepackage{bm}
\usepackage{mathrsfs}
\usepackage[dvipsnames]{xcolor}
\usepackage{xcolor}
\usepackage[normalem]{ulem}
\usepackage{caption}
\begin{document}

\title{Soft bonding in mean field system creates ultrastable glasses}

\author{Ehtesham Anwar}
\affiliation{Polymer Science and Engineering Division, CSIR-National Chemical Laboratory, Pune 411008, India}
\affiliation{Academy of Scientific and Innovative Research (AcSIR), Ghaziabad 201002, India}

\author{Ujjwal Kumar Nandi}
\affiliation{Research and Business Development Office, Tokyo Electric Power Services Co. Ltd, Tokyo, Japan}
\affiliation{{Department of Physics, Kyoto University, Kyoto 606-8502, Japan}}

\author{Srikanth Sastry}
\affiliation{Jawaharlal Nehru Centre for Advanced Scientific Research, Jakkur Campus, Bengaluru 560064, India}

\author{Sarika Maitra Bhattacharyya}
\email{Corresponding author: mb.sarika.ncl@csir.res.in}
\affiliation{Polymer Science and Engineering Division, CSIR-National Chemical Laboratory, Pune 411008, India}
\affiliation{Academy of Scientific and Innovative Research (AcSIR), Ghaziabad 201002, India}

\begin{abstract}

We study a mean field glass former by adding `k' long range pseudo neighbour (PN) bonds per particle to a well studied model glass former, the Kob Andersen  binary mixture Lennard Jones model (KA BMLJ). Real and PN pairs that stay within interaction range form persistent bonds that act as \textit{soft bonds}, and these play a role in kinetic and mechanical stability. 
On a well annealed (WA) parent, they preserve the inherited stability and add their own, giving a two step devitrification.
On a poorly annealed (PA) parent, they are the main source of kinetic ultrastability.  Under athermal quasistatic shear they increase the shear modulus and the steady state stress and, at high PN density, produce strain hardening. For these systems on a WA parent, the yielding is brittle, through a system spanning shear band. The study shows that connectivity and annealing depth together control ultrastability.

\end{abstract}

\maketitle

\textit{Introduction}---
Historically, glasses have been produced by cooling liquids rapidly enough to bypass crystallisation \cite{Cavagna2009,Angell1995,Debenedetti_book,Debenedetti2001,Berthier2011}. Slower cooling generally gives more stable glasses \cite{sastry_inherent_1998,singh_ultrastable_2013}, but there is a limit to stability reached via this route as glass transition temperature falls logarithmically with the cooling rate  \cite{ediger_2017_JCP}.

Considerable effort has therefore gone into alternative routes for preparing ultrastable glasses both via experiments \cite{ediger_science_2007,ultrastable_exp2,ultrastable_exp3,ultrastable_exp4} and computer simulation studies \cite{Pablo_2011,ediger_2017_JCP,Berthier_pinned_2014,Berthier_PRL_2017,Edan_PRE_2019,Tanaka_PRL_2021,Russo_PRL_2025,ozawa_tarjus_pnas_2018,misaki_review_2026,misaki_nat_2023,Anshul_berthier_PRL_2020}. Their stability can be characterised thermodynamically, kinetically and mechanically. Thermodynamic stability is assessed through internal energy and entropy, with lower values indicating greater stability under equivalent conditions. Kinetic stability is often quantified by calorimetry on heating: more stable glasses devitrify at a higher onset temperature, or recover liquid-like behaviour at a higher temperature \cite{ediger_2017_JCP}. Mechanical stability is probed through yielding, where brittle yielding with a system spanning shear band is a characteristic signature \cite{misaki_nat_2023}.

Ediger and co-workers pioneered physical vapour deposition, demonstrating exceptional kinetic stability \cite{singh_ultrastable_2013}. Enhanced surface mobility lets deposited molecules equilibrate before being buried, so the glasses reach densities and enthalpies comparable to the extrapolated equilibrium liquid well below the conventional glass transition temperature obtained from cooling at 10K/min ($T_g$), corresponding to glasses aged for thousands to millions of years \cite{ediger_2017_JCP,singh_ultrastable_2013}. Simulations have reproduced vapour deposition and clarified the mechanisms involved \cite{Berthier_JCP_2023,Berthier_PNAS_2023,misaki_review_2026}. However, the method is suited to thin films, requires carefully controlled deposition rates, can produce structural anisotropy, and is difficult to implement in colloids \cite{misaki_nat_2023}.

In simulations, Swap Monte Carlo is widely used to generate deeply annealed glasses \cite{ozawa_tarjus_pnas_2018,Berthier_PRL_2017,samarjit_parasi_SW_EPL_2014,Anshul_berthier_PRL_2020,berthier_EPL_2017}, with both kinetic \cite{berthier_EPL_2017} and mechanical \cite{ozawa_tarjus_pnas_2018} ultrastability. 
At lower temperatures well below mode coupling transition temperature, where normal molecular dynamic simulations cannot create a well annealed system, cyclic shear at an appropriate strain amplitude and also active forces \cite{srikant_goswami_yielding_2025,sharma_samarjit_activity_2025,priya_samarjit_2025} can drive a poorly annealed system towards better annealed, mechanically stable states \cite{srikant_foffi_2013,srikant_cyclic_2017,srikant_anshul_2019_PRX,srikant_himangsu_pnas_2021,Pallabi_srikant_2022,maity_fatigue_2026,vishnu_samarjit_2023}. Other approaches homogenise local structure or stress: adjusting particle sizes to homogenise local volume fractions suppresses avalanche driven ageing and devitrification \cite{Tanaka_PRL_2021}, and homogenising the local virial stress also gives more stable glasses \cite{Russo_PRL_2025}. Relaxing the particle sizes while quenching the system also yields ultrastable glasses \cite{Edan_PRE_2019}.

Amongst the simulation techniques freezing degrees of freedom is another route. Random pinning enhances kinetic stability \cite{Berthier_pinned_2014}, but increasing the pinning concentration drives a brittle-to-ductile crossover with a finite disorder critical point \cite{Bhanu_samarjit_PRL_2019,Bhanu_samarjit_PRL_2025,Bhanu_samarjit_comPhy_2026}, so it does not necessarily confer mechanical ultrastability. Random bonding between neighbouring particles gives both kinetic and mechanical ultrastability \cite{misaki_nat_2023}. Like pinning, it constrains the degrees of freedom, and the two methods are mathematically related, but bonding preserves translational symmetry whereas pinning explicitly breaks it.

We previously proposed a model that enables a controlled and continuous crossover from a conventional three-dimensional liquid to a fully connected, mean-field-like system \cite{ujjwal_mean_field}. Similar in spirit to the Mari–Kurchan (MK) model \cite{mari_kurchan}, this crossover is achieved by introducing pseudo neighbours, which increase the number of interacting neighbours per particle and thereby enhance the effective connectivity of the system. However, unlike the MK model, which exhibits a gas like radial distribution function in the mean field limit, our model preserves its local structural organisation even at high effective connectivity.
Although the degrees of freedom are not explicitly frozen in this model, it exhibits intriguing similarities to both randomly pinned and randomly bonded systems. As in randomly pinned systems \cite{walter_original_pinning,walter_anh,Biroli_phase_diagram,smarajit_chandan_dasgupta_original_pinning}, the pseudo neighbour (PN) system exhibits a pronounced breakdown of the Adam Gibbs relation, which connects the relaxation dynamics to the configurational entropy \cite{ujjwal_thermodynamics}. This breakdown suggests the possibility of a thermodynamic transition at a temperature below which both self and collective dynamics continue to relax\cite{ujjwal_thermodynamics,Ehtesham2}. Furthermore, investigations of bond breakage dynamics have revealed a large population of persistent bonds between real and pseudo neighbours \cite{Ehtesham2}. Unlike the permanent bonds in randomly bonded systems, these bonds arise because pairs of particles remain within each other's interaction range over extended timescales, effectively behaving as \textit{soft bonds}.
In this work, we demonstrate that the mean field like system exhibits pronounced ultrastability, which we attribute to the presence of these persistent \textit{soft bonds}. 

\textit{Simulation details} We use the well studied 80:20 Kob Andersen BMLJ liquid \cite{Kob_Andersen_1995} at $\rho=1.2$ as the parent liquid. In that, we assign `k' pseudo neighbours to each particle. The total interaction potential is given by $U_{\rm tot}(\mathbf{r}_1,\dots,\mathbf{r}_N)=\sum_{i=1}^{N}\sum_{j>i}^{N}u^{\rm real}(r_{ij})+\tfrac{1}{2}\sum_{i=1}^{N}\sum_{j=1}^{k}u^{\rm pseudo}(r_{ij})$. The pseudo neighbours are chosen in a way that a particle within the range of the real interaction potential is never a pseudo neighbour. So, a pair of interacting particles are either real neighbours or pseudo neighbours \cite{note_model}. If `j' is a pseudo neighbour of `i', then `i' automatically becomes a pseudo neighbour of `j'. The details of the potential parameters and the selection of pseudo neighbour are given in Ref.\cite{note_model}.
The pseudo neighbours are assigned to both well annealed (WA) and poorly annealed (PA) parent liquids. The WA parent liquid is prepared either by thermal annealing or by the cyclic athermal quasistatic shear (AQS) method \cite{Pallabi_srikant_2022,srikant_himangsu_pnas_2021}, and then `k' pseudo neighbours are introduced; the system is denoted as $k_{WA}$, where the subscript gives the annealing history. The PA parent KA system is prepared by heating a well annealed configuration to $T=4.0$, followed by cooling to $T=0.425$ at a constant rate $\kappa=2.2\times10^{-6}$. Pseudo neighbours are then introduced into the resulting configuration at $T=0.425$, and these systems are denoted as $k_{PA}$. The ordinary glass with pseudo neighbours, $k_{\rm ord}$, is obtained by heating a well annealed pseudo neighbour system, $k_{WA}$, through the devitrification temperature up to $T=4.0$ and cooling it back to $T=0.425$ at the same rate, $\kappa=2.2\times10^{-6}$. Kinetic stability is probed by heating, cooling and reheating cycles at a rate $|dT/dt|\approx2.2\times10^{-6}$ for $N=16\,000$, and mechanical stability by AQS simulations using Lees--Edwards boundary conditions for $N=4000$, $16\,000$ and $32\,000$. Further details are given in Secs.~S1--S3 of the Supplementary Information (SI)~\cite{SM}.

\begin{figure}[t]
\centering
\includegraphics[width=1.0\columnwidth]{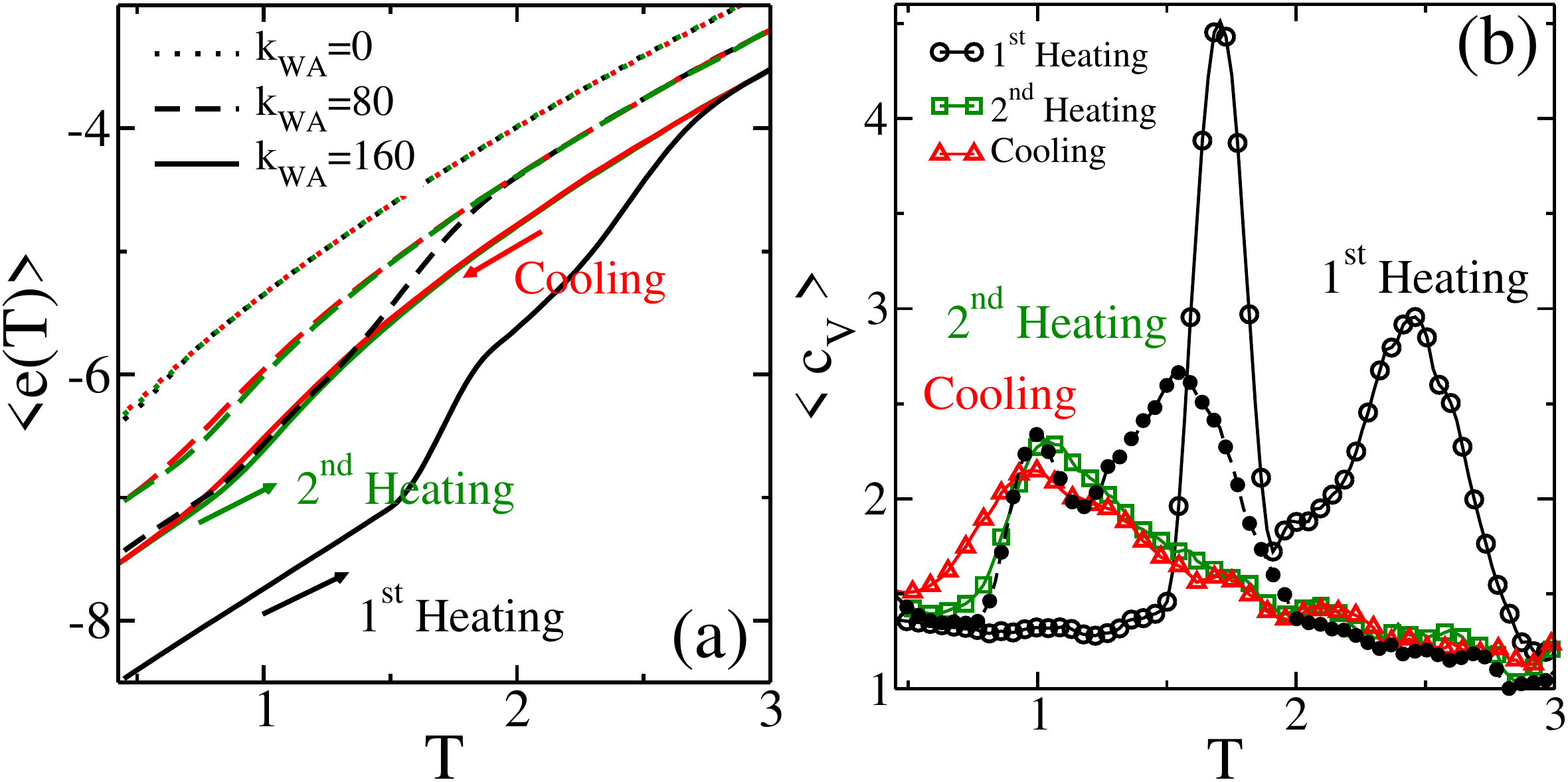}
\caption{Kinetic ultrastability of the pseudo neighbour model.
(a)~Potential energy per particle $\langle e(T)\rangle$ vs.\ $T$ for the first heating (black), cooling (red), and second heating (green) at $|dT/dt| \approx 2.2\times10^{-6}$, for $k_{WA}=0$ (dotted), $80$ (dashed), and $160$ (solid). Hysteresis grows with the number of pseudo neighbours, $k$.
(b)~Specific heat $\langle C_V\rangle = d\langle e(T)\rangle/dT$ for $k_{WA}=160$ (solid) and $k_{WA}=80$ (dashed). The first heating shows (open/filled circle) two peaks, suggesting two step devitrification and a shift to higher $T$ with increasing $k$, while the cooling (triangle) and second heating (square) peaks are smaller and occur at lower $T$. Here we use $N=16\,000$, well annealed parent KA system at $E_{\rm IS}=-7.01$. For details see Fig.S6 in SI \cite{SM}.}
\label{fig:1}
\end{figure}

\textit{Results}---We first investigate the kinetic ultrastability of the well annealed pseudo neighbour system where the parent system is of N=16,000 particles at $E_{\mathrm{IS}}=-7.01$. We subject the systems to successive heating and cooling cycles. Figure~\ref{fig:1}(a) shows the temperature dependence of the ensemble averaged potential energy per particle, $\langle{e(T)}\rangle$ for $k_{WA}$=0 (dotted), $k_{WA}$=80 (dashed), and $k_{WA}$=160 (solid). The pseudo neighbour systems exhibit hysteresis, indicative of kinetic ultrastability. During the first heating cycle, the system remains on the stable glass branch until it reaches the devitrification temperature, at which point it transitions to the liquid state. During cooling, the system remains on the higher energy liquid branch and fails to recover the stable glass state. Thus, conventional cooling at the rate considered here cannot reproduce the ultrastable configurations. The hysteresis, measured by the energy difference between the stable glass and the liquid branch, and the kinetic melting temperature increase with `k'. In contrast, hysteresis is almost absent during the second heating cycle, indicating that the glass formed upon cooling from the liquid is considerably less stable than the initially created pseudo neighbour system.

Figure~\ref{fig:1}(b) shows the temperature dependence of the corresponding specific heat, $(\langle{c_V(T)}\rangle=d\langle{e(T)}\rangle/dT)$. The peak in the specific heat signals the devitrification process. Interestingly, the first heating cycle exhibits a double peak structure, suggesting that devitrification occurs in two stages, which we discuss in detail later. With increasing `k', the specific heat peaks grow during the first heating cycle and shift towards higher temperatures (increase in the devitrification temperature), consistent with enhanced kinetic stability. For both pseudo neighbour systems, the specific heat peak during the cooling and also the second heating cycle is smaller and shifted towards lower temperatures compared with the corresponding first cycle peaks. This confirms that the glass obtained by cooling from the liquid is less stable and undergoes devitrification at a lower temperature, consistent with observations in vapour deposited \cite{ediger_science_2007} and randomly bonded glasses \cite{misaki_nat_2023}.
\begin{figure}[t]
\centering
\includegraphics[width=0.5\textwidth]{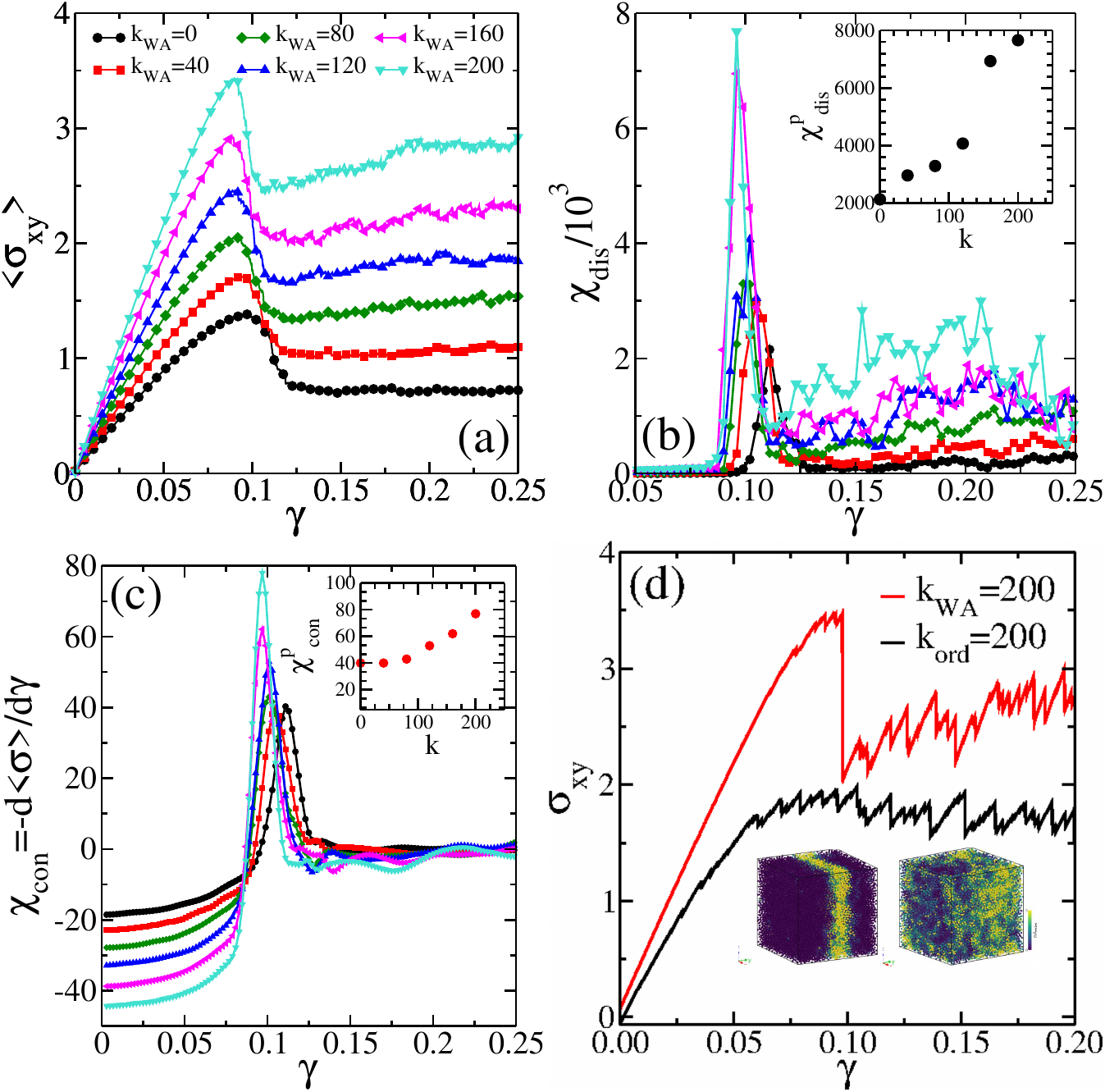}
\caption{Mechanical ultrastability and enhanced brittle yielding in the pseudo neighbour system under AQS .
(a)~Ensemble averaged stress $\langle\sigma_{\mathrm{xy}}\rangle$ vs.\ strain $\gamma$ for $k_{WA}=0$--$200$. The shear modulus, stress overshoot, and steady state stress increase with $k$, while the yield strain, $\gamma_{y}$, decreases.
(b)~Disconnected susceptibility $\chi_{\rm dis}(\gamma)$ vs $\gamma$ for the same systems. Inset: peak height $\chi_{\rm dis}^{p}$ vs.\ $k$.
(c)~Connected susceptibility $\chi_{\rm con}$ vs. $\gamma$ for the same systems. Inset: peak height $\chi_{\rm con}^{p}$ vs.\ $k$. The symbols in (b) and (c) are the same as in (a).
(d)~$\sigma_{\mathrm{xy}}$ vs.\ $\gamma$ for the ultrastable, $k_{WA}=200$ (red) and ordinary, $k_{ord}=200$ (black) glass. Insets: spatial maps of plastic activity, showing a system spanning shear band for the ultrastable glass (left) and diffuse deformation for the ordinary glass (right). Here we use $N=32\,000$, well annealed parent KA system at $E_{\rm IS}=-7.05$. }
\label{fig:mechanical}

\end{figure}

To investigate mechanical ultrastability, we consider a pseudo neighbour system constructed from a WA parent Kob Andersen liquid containing, N=32{,}000 particles, with $E_{\mathrm{IS}}=-7.05$. Figure~\ref{fig:mechanical}(a) shows the ensemble averaged stress $\langle\sigma_{\mathrm{xy}}\rangle$ as a function of strain $\gamma$. At small strains, the slope of the stress vs. strain curve increases with the number of pseudo neighbours, `k', indicating an increase in the shear modulus and, hence, the rigidity of the system. This trend is reminiscent of randomly pinned systems, where increasing the pinning concentration also enhances the shear modulus \cite{Bhanu_samarjit_PRL_2019,Bhanu_samarjit_PRL_2025}. However, in contrast to randomly pinned systems, which exhibit ductile yielding at high pinning concentrations, our system displays brittle yielding via an increasing stress overshoot.  It also shows a higher steady state stress, accompanied by a decrease in the yielding strain $\gamma_y$, as `k' increases. This behaviour is qualitatively similar to that observed in systems containing rod like impurities \cite{Bhanu_samarjit_comPhy_2026}.
The increase in the steady state stress, $\langle\sigma_{\mathrm{SS}}\rangle$, arises primarily from the contribution of pseudo neighbours, and the stress due to real neighbours remains almost the same (Fig.~S2 of the SI~\cite{SM}). Note that not only the real part but also the pseudo part of the stress shows brittle yielding.

To quantify the nature of yielding, in Fig.\ref{fig:mechanical}(b) we plot the 
disconnected susceptibilities $\chi_{dis} = N(\langle \sigma^2\rangle - \langle\sigma\rangle^2)$ as a function of $\gamma$. We find that as `k' increases, the position of the peak, $\chi^{p}_{dis}$, shifts to the left and is at the corresponding $\gamma_{y}$ values obtained from Fig.\ref{fig:mechanical}(a). 
Consistent with earlier observations \cite{ozawa_tarjus_pnas_2018,srikant_himangsu_pnas_2021}, we find that, with more brittle yielding, $\chi_{\mathrm{dis}}^p$ increases with 'k' (inset of Fig.~\ref{fig:mechanical}(b)), while the susceptibility peak becomes narrower.
 A similar observation can also be made from the 
connected susceptibility $\chi_{con} = -d\langle\sigma\rangle/d\gamma$ vs $\gamma$ plot in Fig.\ref{fig:mechanical}(c). Although we do not study the system size effect of the susceptibilities, in Fig.~S5(a) of SI~\cite{SM}, we show that $\chi^{p}_{\mathrm{dis}} \propto (\chi^{p}_{\mathrm{con}})^{2}$ as predicted by the random field Ising model \cite{ozawa_tarjus_pnas_2018}. 

Next, we show (Fig.\ref{fig:mechanical}(d)) that although an ultrastable glass exhibits a pronounced stress overshoot and a system spanning shear band (inset of Fig.\ref{fig:mechanical}(d)) a normally annealed ordinary glass at the same number of pseudo neighbours exhibits ductile yielding and diffused plastic deformation. This observation is consistent with the specific heat results discussed above, which show that heating beyond the devitrification temperature leads to a loss of ultrastability. Although both systems have the same number of pseudo neighbours, their steady state stresses differ, which as we will show later is due to the difference in the number of pseudo bonds which are within the interaction range. Interestingly, after brittle yielding event, the ultrastable glasses exhibit a slight growth of stress, whose rate increases with `k' ( Fig~\ref{fig:mechanical} (a)), implying strain hardening. We find that the pseudo bonds are solely responsible for this strain hardening (Fig~S2 and S3 in the SI~\cite{SM}).

\begin{figure*}[t]
\centering
\includegraphics[width=1.0\textwidth]{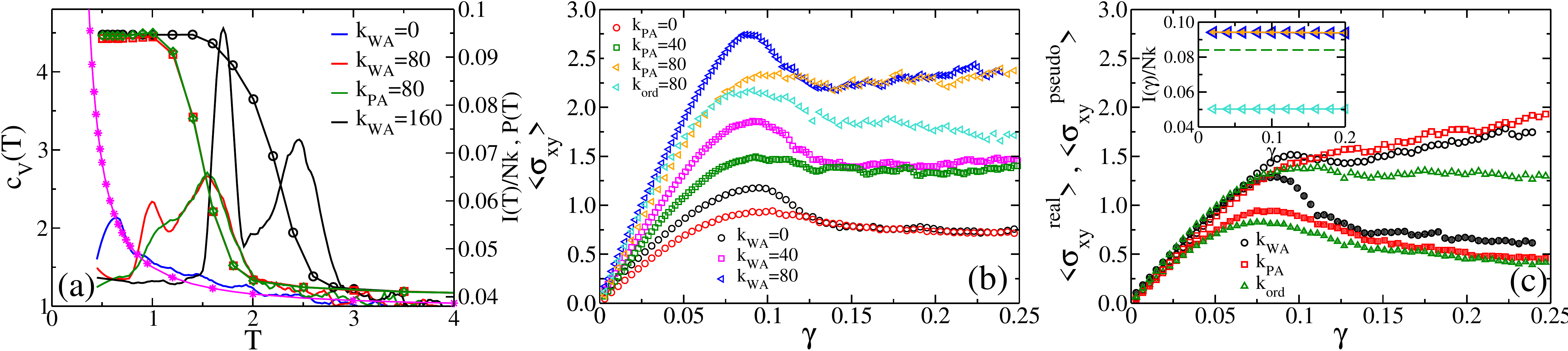}
\caption{Role of the parent configuration:
(a)~Specific heat $\langle{c_V(T)}\rangle$ for PN system created from the WA and PA parent systems with $k_{\rm WA}=0$, $80$, $160$ and $k_{\rm PA}=80$. Right axis: Initial number of pseudo bonds per particle per pseudo neighbour, $I/(Nk)$ for the systems. We also plot the equilibrium $P(T)$.
(b)~$\langle\sigma_{\mathrm{xy}}\rangle$ vs.\ $\gamma$ under AQS for $k_{WA}=k_{PA}=0$, $40$, $80$ and  together with $k_{\rm ord}=80$.  
 (c)~The real $\langle\sigma^{real}_{\mathrm{xy}}\rangle$ (filled symbols) and the pseudo, $\langle\sigma^{pseudo}_{\mathrm{xy}}\rangle$ (open symbols) parts for the $k_{\rm WA}=k_{PA}=k_{ord}=80$ systems. Inset: $I/(Nk)$ vs.\ $\gamma$ for $k_{\rm WA}=k_{PA}=k_{ord}=80$. We also plot the equilibrium $P(T)$ (dashed green line) at T=0.425 where the systems are created. The symbols are the same as in (b).}

\label{fig:parent}
\end{figure*}

\textit{Role of the parent liquid.} The WA parent system \cite{srikant_himangsu_pnas_2021} are known to exhibit enhanced mechanical stability, characterised by brittle yielding \cite{srikant_himangsu_pnas_2021,ozawa_tarjus_pnas_2018,Bhanu_samarjit_PRL_2025} but only marginal kinetic stability, as indicated by the barely present hysteresis in the heating-cooling curve in Fig.~\ref{fig:1}(a).
We investigate how the annealing history of the parent liquid influences the ultrastability imparted by pseudo neighbours. We consider systems containing N=16,000 particles and compare pseudo neighbour systems constructed from WA and PA parent configurations.

In Fig.~\ref{fig:parent}(a), $\langle c_V\rangle(T)$ for the $k_{WA}=80$ system exhibits two distinct peaks, whereas that for the $k_{PA}=80$ exhibits one peak, indicating a two step and a single step devitrification process, respectively. Notably, the peak of the $k_{PA}=80$ system approximately coincides with the second peak of the $k_{WA}=80$ system. Also the contribution to $\langle c_V\rangle(T)$ when separated out into real and pseudo parts (Fig.~S8 in SI \cite{SM}) suggests that the first devitrification step in the $k_{WA}=80$ system is primarily associated with the loss of stability inherited from the WA parent liquid. The second step reflects the contribution of only the pseudo neighbours.  
This difference in the two systems is marginally visible in the heating cooling curve ( Fig.~S7 in SI \cite{SM}).
Comparing the peak of $\langle{c_V(T)}\rangle$ for $k_{WA}=0$ with the first peak of the $k_{WA}=80$ and $k_{WA}=160$ systems, we observe that the peak height increases and its position shifts towards higher temperatures as `k' increases. This suggests that the pseudo neighbours enhance the kinetic stability of the parent well annealed system, and the effect increases with `k'.

To further understand the role of pseudo neighbours in stabilising the PA and WA systems, we examine the initial number of pseudo bonds\cite{note_bonds}, I, normalised by the number of particles, N and pseudo neighbours per particle, k, i.e., $I/(Nk)$. As shown in earlier studies \cite{note_bonds,ujjwal_mean_field,Ehtesham2}, $I/(Nk)=P(T)$, where $P(T) = \int_{r_c}^{L_{\rm max}} dL\, \mathscr{P}(L) \frac{4\pi\int_L^{L+r_c} dr\, r^2 e^{-\beta u(r-L)}}{4\pi\int_L^{L_{\rm box}/2} dr\, r^2 e^{-\beta u(r-L)} + \Delta V}$ is the probability of finding a pseudo neighbour within the cutoff distance ~\cite{note_P,ujjwal_mean_field,Ehtesham2} (see Sec.~S1 of the SI \cite{SM}). However, for the ultrastable systems, where pseudo neighbours are assigned directly to the low temperature parent liquid, we find that in the low temperature region, $I(T)/(Nk)>> P(T)$ (Fig.\ref{fig:parent}(a)). As the temperature increases, I(T)/(Nk) gradually approaches P(T). This excess of initial pseudo bonds over the equilibrium value, $P(T)$, suggests that the enhanced stability is associated with the persistence of these \textit{soft bonds}.

For the two WA systems, during the first devitrification process, which corresponds to the loss of stability inherited from the parent liquid, I(T)/(Nk) decreases only marginally. The second devitrification process occurs as I(T)/(Nk) approaches P(T). Interestingly, despite the differences in their specific heat peak structures, the temperature dependence of I(T)/(Nk) for the $k_{PA}=80$ system closely resembles that of the $k_{WA}=80$ system. This suggests that the specific heat response of the PA system primarily reflects the ultrastability associated with the pseudo bonds. Thus, in the poorly annealed system, kinetic ultrastability is predominantly induced by the pseudob neighbours. In contrast, in the well annealed system, pseudo neighbours play a dual role: they preserve and further enhance the stability inherited from the parent liquid, while also providing an additional contribution to kinetic ultrastability through the formation of persistent \textit{soft bonds}.

In Fig.~\ref{fig:parent}(b), we compare the mechanical response (stress vs. strain curves) of the $k_{PA}$ and $k_{WA}$ systems for different values of `k'. As observed in Fig.~\ref{fig:mechanical}(a), for the well annealed systems, increasing `k' leads to an increase in the shear modulus, a decrease in the yield strain, $\gamma_y$, a sharper stress overshoot, and a higher steady state stress. In contrast, for the poorly annealed systems, increasing `k' increases both the shear modulus and the steady state stress, but no significant stress overshoot is observed. This indicates that the introduction of pseudo neighbours alone does not necessarily lead to brittle yielding; the annealing history of the parent system also plays a crucial role.

Comparing systems with the same number of pseudo neighbours, we find that the well annealed system has a higher shear modulus, which can be attributed to the enhanced stability of its parent configuration. However, the steady state stress, $\langle \sigma_{SS}\rangle$, is nearly identical for the two systems, suggesting that it is primarily determined by the contribution of pseudo neighbours and is relatively insensitive to the annealing history of the parent liquid. For comparison, we also plot the stress vs. strain curve of an ordinary pseudo neighbour system, $k_{\mathrm{ord}}=80$, in Fig.~\ref{fig:parent}(b). Its shear modulus exhibits a behaviour similar to that of the PA system. However, it shows no stress overshoot and attains a lower value of $\langle \sigma_{SS}\rangle$.
In the inset of Fig.~\ref{fig:parent}(c), we plot $I(\gamma)/(Nk)$ as a function of strain, $\gamma$, for the $k_{WA}=80$, $k_{PA}=80$, and $k_{{ord}}=80$ systems. We also indicate the equilibrium value of P(T) at T=0.425, corresponding to the temperature of the parent liquid. We find that $I(\gamma)/(Nk)$ for the ordinary system is substantially lower than that for the $k_{WA}=80$ and $k_{PA}=80$ systems, and also P(T), consistent with its lower $\langle \sigma_{SS}\rangle$ value. In contrast, the $k_{WA}=80$ and $k_{PA}=80$ systems have comparable values of $I(\gamma)/(Nk)$, both exceeding the equilibrium value of P(T). Thus, both systems retain an excess of pseudo bonds relative to an equilibrated system at the same temperature. Despite this similarity in their pseudo neighbour configurations, brittle yielding accompanied by shear band formation is observed only in the well annealed system (Inset Fig.~S5(b) in the SI \cite{SM}). 

This further demonstrates that, as with kinetic stability, pseudo neighbours play a dual role in determining mechanical stability.
On the one hand, the pseudo neighbours enhance the mechanical stability of the well annealed parent system (larger overshoot, sharper yielding). On the other hand, they add stiffness and strain hardening through the connectivity of the \textit{soft bonds}, which is present in both well and poorly annealed parents. This is evident in Fig.~\ref{fig:parent}(c), where we separately plot the real and pseudo contributions to the stress, $\langle\sigma^{\mathrm{real}}{xy}\rangle$ and $\langle\sigma^{\mathrm{pseudo}}{xy}\rangle$, respectively. The absence of strain hardening in ordinary glass suggests that the excess pseudo bonds in ultrastable systems are responsible for this behaviour. Simulations at larger strains show that strain hardening eventually ceases, and the stress reaches a steady state value (see Fig.S4 in the SI \cite{SM}).

Finally, we note that, for all systems, the strain dependence of $I/(Nk)$ is weak, in contrast to its pronounced temperature dependence. This suggests that the loss of ultrastability associated with the excess pseudo bonds occurs at strains beyond the range investigated here.

\textit{Discussion and conclusions}---In an earlier study, we showed that the bonds between real and pseudo neighbours persist over long times and act as \textit{soft bonds} \cite{Ehtesham2}. Here we show that these soft bonds make the system ultrastable, both kinetically and mechanically, and that they play a dual role in both: they provide stability through the connectivity they add, and they enhance the stability inherited from the parent.

Kinetic ultrastability is the more robust one. It appears on both the well annealed and the poorly annealed parent, and it grows with `k': the devitrification temperature rises, and the stable glass branch lies further below the liquid branch. We show that when pseudo neighbours are assigned to a low temperature parent, an excess of interacting pseudo bonds is present over the equilibrium value, consistent with a stronger bond network. In the poorly annealed parent, the soft bonds are the main source of ultrastability, giving one devitrification step. In the well annealed parent, they preserve and enhance the inherited stability of the parent liquid and add their own, giving rise to two steps in the devitification process: the loss of the inherited stability, with the number of pseudo bonds falling only marginally, and then the decline of the pseudo bonds toward their equilibrium value. Both the inherent stability and the added stability increase with increasing `k'.

Study of mechanical properties show that the pseudo bonds always stiffen the glass, raising the shear modulus and the steady state stress. The latter is the same in both parents because both retain the same excess of \textit{soft bonds}.
These bonds also enhance the mechanical stability of the well annealed glass with a stress overshoot followed by brittle yielding and susceptibilities that grow with `k'. 
Thus mechanical ultrastability, meaning brittle yielding with a system spanning shear band, requires both ingredients, the stability of the parent and the presence of \textit {soft bonds}. A pseudo neighbour glass heated through its devitrification and recooled, loses its well annealed state and its excess \textit{soft bonds} and thus both forms of ultrastability.

After yielding, the real neighbour stress softens while the pseudo bond stress grows over a strain range, giving rise to strain hardening, before it reaches a steady state stress at an even larger strain value. This strain hardening is analogous to that observed in polymer glasses \cite{Singh2026,strain_hardening_macro}; the pseudo bonds form a load bearing network. Connectivity and annealing depth thus act together as a two parameter control of ultrastability. 

What does this tell us about real glasses? The model is not meant to describe a particular material, but it shows that (i) a long lived \textit{soft bond} network present in excess of its equilibrium value can by itself make a glass kinetically ultrastable, in addition to the stability inherited from deep annealing; (ii) neither stiffness nor kinetic ultrastability implies brittleness, since brittle yielding with a shear band also requires a well annealed structure; and (iii) a persistent \textit{soft bond} network produces strain hardening. In systems with long lived or tunable bonds, such as polymers, network glasses or bonded colloids, the excess of persistent bonds over the equilibrium value may therefore serve as a control parameter of ultrastability. It will be interesting to see whether an experimental system, perhaps polymeric, can be created in which both connectivity and annealing depth can be controlled.

\vspace{8mm}

\textit{Acknowledgement}---
The authors thank Himangshu Bhaumik for providing well annealed configuration data.
\textit{References}


\clearpage
\onecolumngrid
\begin{center}
  {\large\bfseries End Matter}\\[-0.2ex]
  \rule{\textwidth}{0.4pt}
\end{center}
\vspace{-0.5ex}
\twocolumngrid

\noindent{\textit{Appendix A: System Size Effect}}---Even at the same degree of annealing, yielding becomes less brittle as the system size decreases \cite{srikant_himangsu_pnas_2021,ozawa_tarjus_pnas_2018}. To investigate how this finite-size effect influences the yielding behaviour of PN systems, we consider three system sizes, at a similar degree of annealing, $N=4000$, $16000$, and $32000$, and introduce pseudo neighbours into each system. Our earlier study\cite{Ehtesham2} showed that PN systems of different sizes exhibit similar behaviour when they have the same pseudo neighbour density, $\rho_k = \int_{r_c}^{L_{\rm max}} \dfrac{k\,\mathcal{P}(L)}{V - \frac{4}{3}\pi L^{3}}\, dL$ and also the same distribution of $\mathcal{P}(L)$. Accordingly, we keep the distribution of $\mathcal{P}(L)$ fixed across all system sizes and consider three pseudo neighbour densities: $\rho_k=0$ (the KA system), $\rho_k=0.006$, and $\rho_k=0.012$ (see Sec.~S5 of the SI~\cite{SM}). 
\begin{figure}[b!]
\centering
\includegraphics[width=0.45\textwidth]{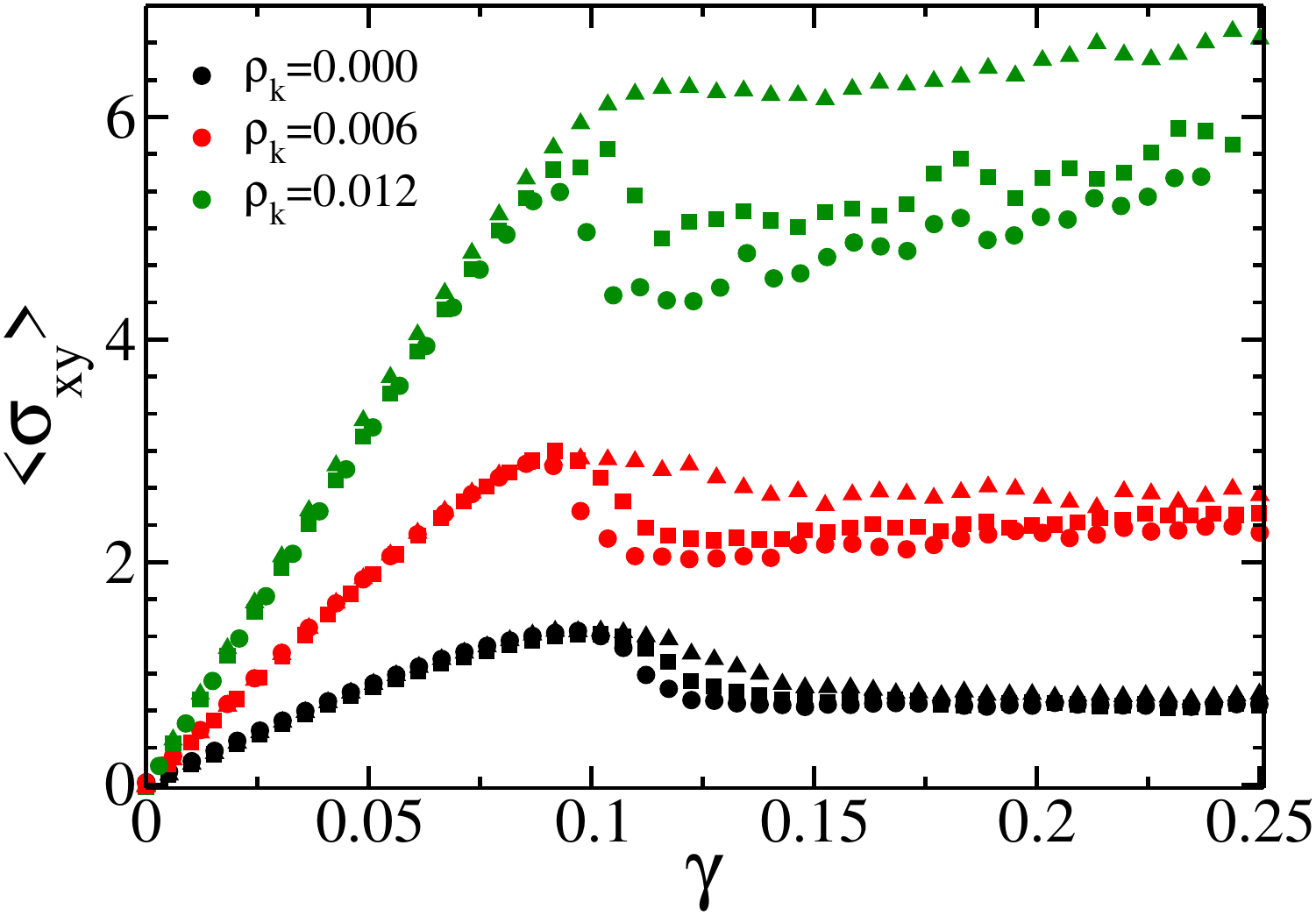}
\caption{
System size dependence of yielding in the pseudo neighbour system.
The stress $\sigma$ vs.\ strain $\gamma$ for pseudo neighbour densities $\rho_k=0$ (black), $0.006$ (red), and $0.012$ (green), and system sizes $N=4000$ (triangles), $16\,000$ (squares), and $32\,000$ (circles). The parent systems are all well annealed system at $E_{IS}=-7.05$. 
}
\label{fig:4}
\end{figure}

We find that, for a given $\rho_k$, the initial slopes of the stress strain curves are the same across the three system sizes (Fig.~\ref{fig:4}), supporting our assertion~\cite{Ehtesham2} that systems with the same $\rho_k$ and $\mathcal{P}(L)$ have similar initial elastic response. For $N=4000$ no clear stress overshoot is observed at any $\rho_k$ studied. For $N=16000$ an initial overshoot followed by a drop, characteristic of brittle yielding, is observed, and it becomes more prominent for $N=32000$. Thus the finite-size dependence of the brittleness persists in pseudo neighbour systems.

For $\rho_k=0$ the steady state stress is the same across system sizes, despite their different yielding behaviour. For $\rho_k=0.006$ the stress for different sizes merges at large strain and shows a marginal growth. For the highest density, $\rho_k=0.012$, the stress increases markedly at large strain. We interpret this post yield increase as strain hardening, which, as shown before, arises from the pseudo neighbour part of the stress and grows with the pseudo neighbour density (see Sec.~S3 and Figs.~S2 and S3 of the SI~\cite{SM}).

\onecolumngrid  
\clearpage
\setcounter{figure}{0}
\setcounter{table}{0}
\setcounter{equation}{0}
\renewcommand{\thefigure}{S\arabic{figure}}
\renewcommand{\thetable}{S\arabic{table}}
\renewcommand{\theequation}{S\arabic{equation}}
\newcounter{sibib}
\newcommand{\SIsec}[1]{\par\vspace{2ex}\begin{center}{\small\MakeUppercase{#1}}\end{center}\vspace{-1ex}\nopagebreak}
\newcommand{\SIsubsec}[1]{\par\vspace{1ex}\begin{center}{\small\bfseries #1}\end{center}\vspace{-1ex}\nopagebreak}

\begin{center}
{\large\bfseries Supplementary Material for ``Soft bonding in mean field system creates ultrastable glasses''}\\[2ex]
Ehtesham Anwar,$^{1,2}$ Ujjwal Kumar Nandi,$^{3,4}$ Srikanth Sastry,$^{5}$ and Sarika Maitra Bhattacharyya$^{1,2,*}$\\[1ex]
{\small
$^{1}$Polymer Science and Engineering Division, CSIR-National Chemical Laboratory, Pune 411008, India\\
$^{2}$Academy of Scientific and Innovative Research (AcSIR), Ghaziabad 201002, India\\
$^{3}$Research and Business Development Office, Tokyo Electric Power Services Co. Ltd, Tokyo, Japan\\
$^{4}$Department of Physics, Kyoto University, Kyoto 606-8502, Japan\\
$^{5}$Jawaharlal Nehru Centre for Advanced Scientific Research, Jakkur Campus, Bengaluru 560064, India\\[1ex]
$^{*}$mb.sarika.ncl@csir.res.in}
\end{center}
\vspace{1ex}

\SIsec{S1. Model Details and Simulation Protocols}

The system consists of $N$ particles that interact with each other through a standard Lennard Jones (LJ) potential. In addition, each particle interacts with ``pseudo neighbours '', i.e.\ particles that are not close in space, via a shifted LJ potential. The total potential energy is
\begin{equation}
U_{\rm tot}(\mathbf{r}_1,\dots,\mathbf{r}_N)
=\sum_{i=1}^{N}\sum_{j>i}^{N}u^{\rm real}(r_{ij})
+\frac{1}{2}\sum_{i=1}^{N}\sum_{j=1}^{k}u^{\rm pseudo}(r_{ij})
=U^{\rm real}+U^{\rm pseudo}_k 
\label{eq:Utot}
\end{equation}
The first term is the regular (real) interaction between particles. The second term is the interaction of each particle with its $k$ pseudo neighbours. The factor $1/2$ avoids double counting of pseudo pairs (see below). For $k=0$ the model reduces to the pure LJ system.

\textit{Real interaction}---
The base system is the 80:20 Kob-Andersen binary Lennard-Jones mixture [1] of $N$ particles, with
\begin{equation}
u^{\rm real}_{\alpha\beta}(r)=4\epsilon_{\alpha\beta}\!\left[\left(\frac{\sigma_{\alpha\beta}}{r}\right)^{12}-\left(\frac{\sigma_{\alpha\beta}}{r}\right)^{6}+c_0+c_2\left(\frac{r}{\sigma_{\alpha\beta}}\right)^{2}\right],\qquad r<r_c=2.5\,\sigma_{\alpha\beta},
\label{eq:ureal}
\end{equation}
and zero otherwise, where $\alpha,\beta\in\{A,B\}$, $\sigma_{AA}=1$, $\sigma_{AB}=0.8$, $\sigma_{BB}=0.88$, $\epsilon_{AA}=1$, $\epsilon_{AB}=1.5$, $\epsilon_{BB}=0.5$. The constants $c_0=4x_c^{-6}-7x_c^{-12}\approx0.01627$ and $c_2=6x_c^{-14}-3x_c^{-8}\approx-0.001950$, with $x_c=r_c/\sigma_{\alpha\beta}=2.5$, are fixed by requiring that the potential and its derivative vanish at $r_c$, so that both the potential and the force go smoothly to zero. All particles have unit mass. Lengths, energies and times are in units of $\sigma_{AA}$, $\epsilon_{AA}$ and $\sqrt{m\sigma_{AA}^2/\epsilon_{AA}}$, with $k_B=1$. The number density is $\rho=1.2$.

\begin{figure}[H]\centering

\centering
\includegraphics[width=\textwidth]{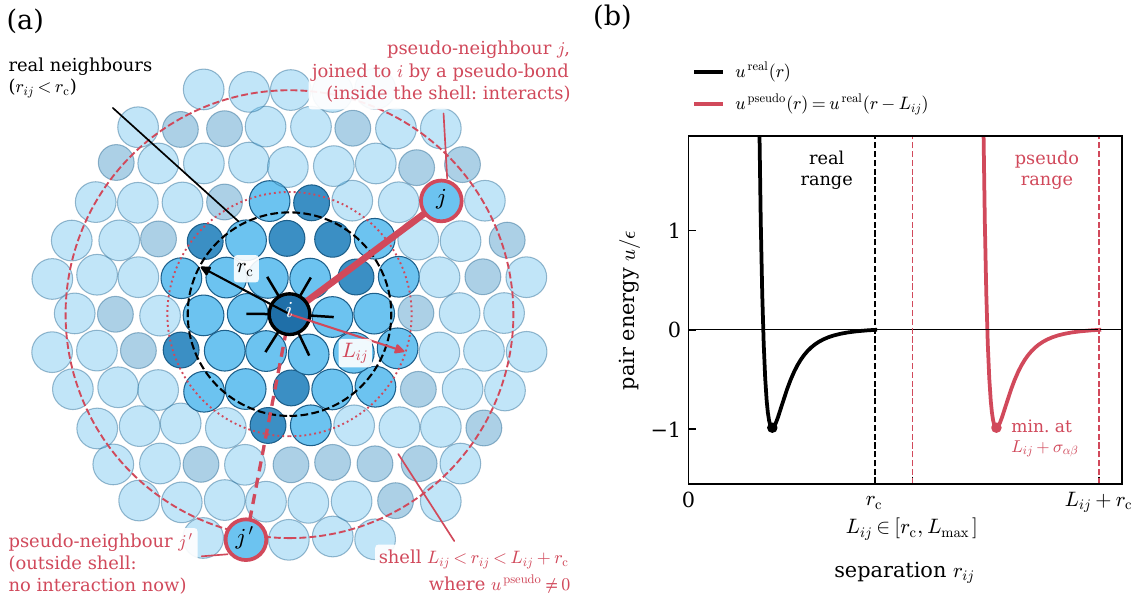}
\caption{\textit{Schematic of the pseudo neighbour model}---
(a)~Two-dimensional sketch of the three-dimensional system (not to scale). Particle $i$ interacts through $u^{\rm real}$ with all particles within $r_{\rm c}=2.5\,\sigma_{\alpha\beta}$ (dashed black circle). In addition, it is permanently joined to $k$ pseudo neighbours $j$ with $r_{ij}>r_{\rm c}$ in the reference configuration, each through a fixed offset $L_{ij}\in[r_{\rm c},L_{\max}]$. The pseudo interaction $u^{pseudo}(r_{ij})=u^{\rm real}(r_{ij}-L_{ij})$ is non-zero only if $j$ lies in the shell $L_{ij}<r_{ij}<L_{ij}+r_{\rm c}$ (red). The pseudo neighbour $j$ lies in the shell and interacts, whereas $j'$ lies outside it and does not interact at present, but remains bonded to $i$ and can re-enter the shell.
(b)~The real potential and the shifted pseudo potential for one pair, drawn for $L_{ij}=3.0\,\sigma_{\alpha\beta}$ with the A--A Lennard-Jones parameters. The pseudo potential has its minimum near $r_{ij}\simeq L_{ij}+\sigma_{\alpha\beta}$, far from the first-neighbour shell.}
\label{fig:model}
\end{figure}

\textit{Pseudo interaction}---
Following Ref.~[2], the pseudo interaction couples each particle to $k$ pseudo neighbours that are far away beyond $r_{c}$. It is modelled by the real potential shifted by a pair-specific length $L_{ij}$,

\begin{equation}
u^{\rm pseudo}_{ij}(r_{ij})
=u^{\rm real}_{\alpha\beta}(r_{ij}-L_{ij})
=
\begin{cases}
4\epsilon_{\alpha\beta}\left[
\left(\frac{\sigma_{\alpha\beta}}{r_{ij}-L_{ij}}\right)^{12}
-\left(\frac{\sigma_{\alpha\beta}}{r_{ij}-L_{ij}}\right)^{6}
+c_0+c_2\left(\frac{r_{ij}-L_{ij}}{\sigma_{\alpha\beta}}\right)^2
\right],
& r_{ij}-L_{ij}<r_c,\\[6pt]
0, & \text{otherwise}.
\end{cases}
\label{eq:upseudo}
\end{equation}

\noindent
which has its minimum near $r_{ij}\simeq L_{ij}+\sigma_{\alpha\beta}$, far from the first-neighbour shell (Fig.~\ref{fig:model}).  

For each particle $i$, we first assigned `k' number of pseudo neighbour $j$ where $r_{ij}>r_{c}$. This ensures that pseudo-neighbours are always beyond $r_{c}$. 
For each pseudo neighbour, we randomly assign $L_{ij}$ in the range $r_c\le L_{ij}\le L_{\max}$, where $L_{\max}\le L_{\rm box}/2-r_c$ and $L_{\rm box}$ is the size of the simulation box. 
The condition $L_{\max}\le L_{\rm box}/2-r_c$ ensures that the interaction range is inside the sphere of radius $L_{\rm box}/2$.
The distribution of these random variables is denoted by $\mathcal{P}(L_{ij})$; we consider a uniform distribution here. This procedure makes each particle $i$ interact not only with the particles within the cutoff distance, but in addition with $k$ particles that can be far away. Once particle $j$ is chosen as a pseudo neighbour of particle $i$, particle $i$ automatically becomes a pseudo neighbour of particle $j$ (with the same $L_{ij}$), which gives rise to the factor $1/2$ in the second term of Eq.~(\ref{eq:Utot}). The lists and the $L_{ij}$ are fixed once assigned and are not changed by heating, cooling or shear. 
The choice of pseudo particles is made such that if two particles interact, then they either interact via $u^{\rm real}(r_{ij})$ or via $u^{\rm pseudo}(r_{ij})$, never both. This is ensured by the pseudo neighbour potential where once a particle is assigned as a pseudo neighbour, the time dependent interparticle distance $r_{ij}(t) \ge L_{ij}$ and in our model $L_{ij}>r_{c}$, which implies $r_{ij}(t) > r_{c}$. The system, as defined here, can be simulated using standard simulation algorithms. We use $L_{\max}=4.0$ here. 
The real space structure is unchanged by the pseudo neighbours [2, 3].

\textit{Pseudo neighbour interaction probability  ${P_L}$}---
A pseudo pair with offset $L$ (where, L=$L_{ij}$) contributes to the energy only if $r_{ij}-L<r_c$, i.e.\ if $j$ lies within the range of the shifted potential (the shell in Fig.~\ref{fig:model}a).  Neglecting the indirect interactions (via the direct neighbours) between the tagged particle and the pseudo neighbour, one can
express the probability for a pair with offset $L$ as[2]
\begin{equation}
P_L(T)=\frac{4\pi\int_L^{L+r_c}dr\,r^2e^{-\beta u(r-L)}}{4\pi\int_L^{L_{\rm box}/2}dr\,r^2e^{-\beta u(r-L)}+\Delta V},\qquad
 \Delta V=L_{\rm box}^3\left(1-\frac{\pi}{6}\right),
\label{eq:PL}
\end{equation}
where $\beta=1/T$ and $\Delta V$ is the part of the cubic box outside the sphere of radius $L_{\rm box}/2$. The factor $4\pi$ comes from the angular integration over the sphere. Averaging over the distribution of offsets gives
\begin{equation}
P(T)=\int_{r_c}^{L_{\max}}dL\,\mathcal{P}(L)\,P_L(T),
\label{eq:Pavg}
\end{equation}
and for the binary mixture $P(T)=x_A^2P_{AA}(T)+2x_Ax_BP_{AB}(T)+x_B^2P_{BB}(T)$, with $x_\alpha$ the concentration of species $\alpha$. Since $P$ does not depend on $k$, the number of pseudo bonds that actually interact is $k_e=kP(T)$. $P(T)$ increases as $T$ decreases, reaching $1$ for $T=0$ [2].

The pseudo neighbour interaction probability can also be calculated from simulation studies.  We count how many of the pseudo pairs are bonded in a given configuration. A pseudo pair $(i,j)$, with $j$ in the pseudo neighbour list of $i$, is counted as a pseudo bond when it feels the pseudo interaction, i.e.\ when $u^{\rm pseudo}_{ij}(r_{ij})\neq 0$, which means $r_{ij}-L_{ij}\le r_c=2.5\,\sigma_{\alpha\beta}$. A pair outside this range is not counted, but it remains in the list and can re-enter the range later. The initial number of pseudo bonds is therefore
\begin{equation}
I=\sum_{i=1}^{N}\sum_{j=1}^{k}\Theta\!\left[\,2.5\,\sigma_{\alpha\beta}-\left(r_{ij}-L_{ij}\right)\right],
\end{equation}
where $\Theta$ is the Heaviside step function and the sum runs over the pseudo neighbour lists of all particles. It is found that $I/Nk =P(T)$ [3].

\SIsec{S2. Sample preparation}

\paragraph{Well-annealed (WA) System}---
The $N=16\,000$ and $N=32\,000$  parent ($k=0$) systems are annealed mechanically by cyclic shear deformation, which takes a glass to progressively lower inherent structure energies until the inherent structure energy saturates at $E_{\rm IS}\approx-7.01$ and $E_{\rm IS}\approx-7.05$ for $N=16\,000$ and $E_{\rm IS}\approx-7.05$ for $N=32\,000$, following the procedures of Refs.~[4, 5]. The $N=4\,000$ parent system is thermally annealed upto $E_{\rm IS}\approx-7.05$. The pseudo neighbours are assigned to the annealed configurations.  The temperatures corresponding to the respective inherent structure energies are $T\approx0.425$ for $N=16\,000$ and $T=0.37$ for $N=32\,000$, $N=16\,000$ and $N=4\,000$.

\paragraph{Poorly annealed (PA) System}---
The PA parent system is obtained by heating the well annealed $k=0$ configuration to $T=4.0$ and cooling it back at the rate $|dT/dt|=2.2\times10^{-6}$ to $T=0.37$ for $N=32\,000$ and $T=0.425$ for $N=16\,000$. The pseudo neighbours are then assigned in the same way as for the WA system. 
\paragraph{Ordinary glass}---
The ordinary glass is obtained from the ultrastable pseudo neighbour system by heating at the rate $|dT/dt|=2.2\times10^{-6}$ through devitrification till $T=4.0$ and then cooling back at the same rate to $T=0.37$ for $N=32\,000$ and $T=0.425$ for $N=16\,000$, keeping the same pseudo neighbour lists and $L_{ij}$. 

 The potential energy per particle $e(T)$ is averaged over 10 independent samples, and the specific heat $C_V=d\langle e\rangle/dT$ is obtained by finite differences of $\langle e\rangle$ after smoothing over a window of 20 points.

\SIsec{S3. Athermal quasistatic shear and stress Calculation}
 
\textit{AQS protocol}---
Simple shear is applied by Lees-Edwards boundary conditions in steps $\delta\gamma=10^{-4}$, each step is an affine transformation $x_i\to x_i+\delta\gamma\,y_i$, followed by energy minimization with FIRE at $T=0$. The system sizes are $N=4000$, $16\,000$, $32\,000$. Ensemble averages use $20$ realizations for $N=32\,000$ and $30$ for $N=4000$ and $N=16\,000$.

\textit{Stress calculation}---
We derive $\sigma_{xy}=V^{-1}\,dU/d\gamma$ for the real and pseudo interactions.
 
\emph{(i) Geometry of the strained box.}
Let $\tilde{\mathbf r}_{ij}=(\tilde x_{ij},\tilde y_{ij},\tilde z_{ij})$ be the separation of particles $i$ and $j$ in the box-frame coordinates, which are the coordinates the Lees--Edwards boundary conditions act on. At strain $\gamma$ the physical separation is
\begin{equation}
x_{ij}(\gamma)=\tilde x_{ij}+\gamma\,\tilde y_{ij},\qquad
y_{ij}(\gamma)=\tilde y_{ij},\qquad
z_{ij}(\gamma)=\tilde z_{ij},
\label{eq:SIstrain}
\end{equation}
so that
\begin{equation}
r_{ij}^2(\gamma)=\big(\tilde x_{ij}+\gamma\tilde y_{ij}\big)^2+\tilde y_{ij}^2+\tilde z_{ij}^2 .
\label{eq:SIr2}
\end{equation}
Differentiating Eq.~\eqref{eq:SIr2} at fixed $\tilde{\mathbf r}_{ij}$,
\begin{equation}
2r_{ij}\frac{\partial r_{ij}}{\partial\gamma}
=2\big(\tilde x_{ij}+\gamma\tilde y_{ij}\big)\tilde y_{ij}
\;\;\Longrightarrow\;\;
\frac{\partial r_{ij}}{\partial\gamma}=\frac{x_{ij}(\gamma)\,y_{ij}(\gamma)}{r_{ij}(\gamma)} 
\label{eq:SIdrdgamma}
\end{equation}
This result depends only on the geometry of the shear. It holds for any pair interaction that depends only on $r_{ij}$, including the pseudo interaction. The pair is assumed to keep the same periodic image while $\gamma$ is varied.
 
\emph{(ii) Total derivative equals explicit derivative.}
In AQS shear the configuration is relaxed after every strain step, so the box-frame coordinates $\{\tilde{\mathbf s}_i\}$ depend on $\gamma$. Write $U=U(\gamma,\{\tilde{\mathbf s}_i(\gamma)\})$. Then
\begin{equation}
\frac{dU}{d\gamma}=\left.\frac{\partial U}{\partial\gamma}\right|_{\{\tilde{\mathbf s}_i\}}
+\sum_i\frac{\partial U}{\partial\tilde{\mathbf s}_i}\cdot\frac{d\tilde{\mathbf s}_i}{d\gamma}
=\left.\frac{\partial U}{\partial\gamma}\right|_{\{\tilde{\mathbf s}_i\}} 
\label{eq:SIdU}
\end{equation}
The second term vanishes because every configuration along the AQS path is a local energy minimum, so $\partial U/\partial\tilde{\mathbf s}_i=0$. The non-affine relaxation therefore does not enter $dU/d\gamma$. At a plastic event $U(\gamma)$ remains continuous but its slope jumps, which is the stress drop.
 
\emph{(iii) Real neighbours.}
With $U^{\rm real}=\sum_{i<j}u^{\rm real}_{ij}(r_{ij})$ and Eq.~\eqref{eq:SIdrdgamma},
\begin{equation}
\frac{\partial U^{\rm real}}{\partial\gamma}
=\sum_{i<j}\frac{\partial u^{\rm real}_{ij}}{\partial r_{ij}}\frac{\partial r_{ij}}{\partial\gamma}
=\sum_{i<j}\frac{\partial u^{\rm real}_{ij}}{\partial r_{ij}}\,\frac{x_{ij}\,y_{ij}}{r_{ij}} 
\label{eq:SIreal}
\end{equation}
The $x$-component of the force on $i$ due to $j$ is
\begin{equation}
F^{\rm real}_{x,ij}=-\frac{\partial u^{\rm real}_{ij}}{\partial x_i}
=-\frac{\partial u^{\rm real}_{ij}}{\partial r_{ij}}\frac{\partial r_{ij}}{\partial x_i}
=-\frac{\partial u^{\rm real}_{ij}}{\partial r_{ij}}\frac{x_{ij}}{r_{ij}},
\label{eq:SIforce}
\end{equation}
so Eq.~\eqref{eq:SIreal} is the virial expression
\begin{equation}
\sigma^{\rm real}_{xy}\equiv\frac1V\frac{\partial U^{\rm real}}{\partial\gamma}
=-\frac1V\sum_{i<j}F^{\rm real}_{x,ij}\,y_{ij},\qquad V=L_{\rm box}^3 
\label{eq:SIsigreal}
\end{equation}
 
\emph{(iv) Pseudo neighbours.}
The pseudo energy is $U^{\rm pseudo}=\tfrac12\sum_i\sum_{j=1}^{k}u^{\rm pseudo}_{ij}(r'_{ij})$, with $r'_{ij}=r_{ij}-L_{ij}$. The factor $\tfrac12$ is there because the lists are symmetric, so $\sum_i\sum_{j=1}^k$ counts every pair twice. The length $L_{ij}$ is a label assigned once and kept fixed, so it does not depend on $\gamma$ or on the particle positions. Hence
\begin{equation}
\frac{\partial r'_{ij}}{\partial r_{ij}}=1,\qquad
\frac{\partial r'_{ij}}{\partial\gamma}=\frac{\partial r_{ij}}{\partial\gamma}=\frac{x_{ij}y_{ij}}{r_{ij}},
\end{equation}
and by the chain rule
\begin{equation}
\frac{\partial U^{\rm pseudo}}{\partial\gamma}
=\frac12\sum_i\sum_{j=1}^{k}\frac{\partial u^{\rm pseudo}_{ij}}{\partial r'_{ij}}\,
\frac{\partial r'_{ij}}{\partial r_{ij}}\frac{\partial r_{ij}}{\partial\gamma}
=\frac12\sum_i\sum_{j=1}^{k}\frac{\partial u^{\rm pseudo}_{ij}}{\partial r'_{ij}}\,\frac{x_{ij}\,y_{ij}}{r_{ij}} 
\label{eq:SIpseudo}
\end{equation}
The pseudo force follows in the same way,
\begin{equation}
F^{\rm pseudo}_{x,ij}=-\frac{\partial u^{\rm pseudo}_{ij}}{\partial x_i}
=-\frac{\partial u^{\rm pseudo}_{ij}}{\partial r'_{ij}}\frac{x_{ij}}{r_{ij}},
\end{equation}
and therefore
\begin{equation}
\sigma^{\rm pseudo}_{xy}\equiv\frac1V\frac{\partial U^{\rm pseudo}}{\partial\gamma}
=-\frac1V\,\frac12\sum_i\sum_{j=1}^{k}F^{\rm pseudo}_{x,ij}\,y_{ij}
\label{eq:SIsigpseudo}
\end{equation}
 
\emph{(v) Total stress.}
Each pair interacts through exactly one of the two potentials, so the energies add, $U^{\rm total}=U^{\rm real}+U^{\rm pseudo}$, and
\begin{equation}
\sigma^{\rm total}_{xy}=\frac1V\frac{dU^{\rm total}}{d\gamma}=\sigma^{\rm real}_{xy}+\sigma^{\rm pseudo}_{xy}.
\label{eq:SItotal}
\end{equation}
\emph{(vi) Magnitude of the pseudo contribution.}
Writing $\hat n_{ij}=\mathbf r_{ij}/r_{ij}$, the geometric factor in Eqs.~\eqref{eq:SIreal} and \eqref{eq:SIpseudo} is
\begin{equation}
\frac{x_{ij}y_{ij}}{r_{ij}}=r_{ij}\,\hat n_{x,ij}\hat n_{y,ij},
\end{equation}
so each pair contributes in proportion to its separation. Real pairs have $r_{ij}<r_c$. Pseudo pairs interact only when $L_{ij}<r_{ij}<L_{ij}+r_c$, i.e.\ $r_{ij}>r_c$, so they are much more widely separated. Although  $\partial u^{\rm real}_{ij}/\partial r_{ij}$ in Eq.~\eqref{eq:SIreal} and $\partial u^{\rm pseudo}_{ij}/\partial r'_{ij}$ in Eq.~\eqref{eq:SIpseudo} are of comparable magnitude, a pseudo neighbour contributes to the stress much more than a real neighbour as a pseudo pair carries a larger lever arm than a real pair. The total pseudo contribution also grows with the number $k_e=kP$ of pseudo bonds that interact, and it exceeds the real contribution at large $k$ (Fig.~\ref{supply_fig2}).

\SIsubsec{Stress Strain curves}
 
\begin{figure}[H]
   \centering
 \centering
      \includegraphics[width=1.0\linewidth]{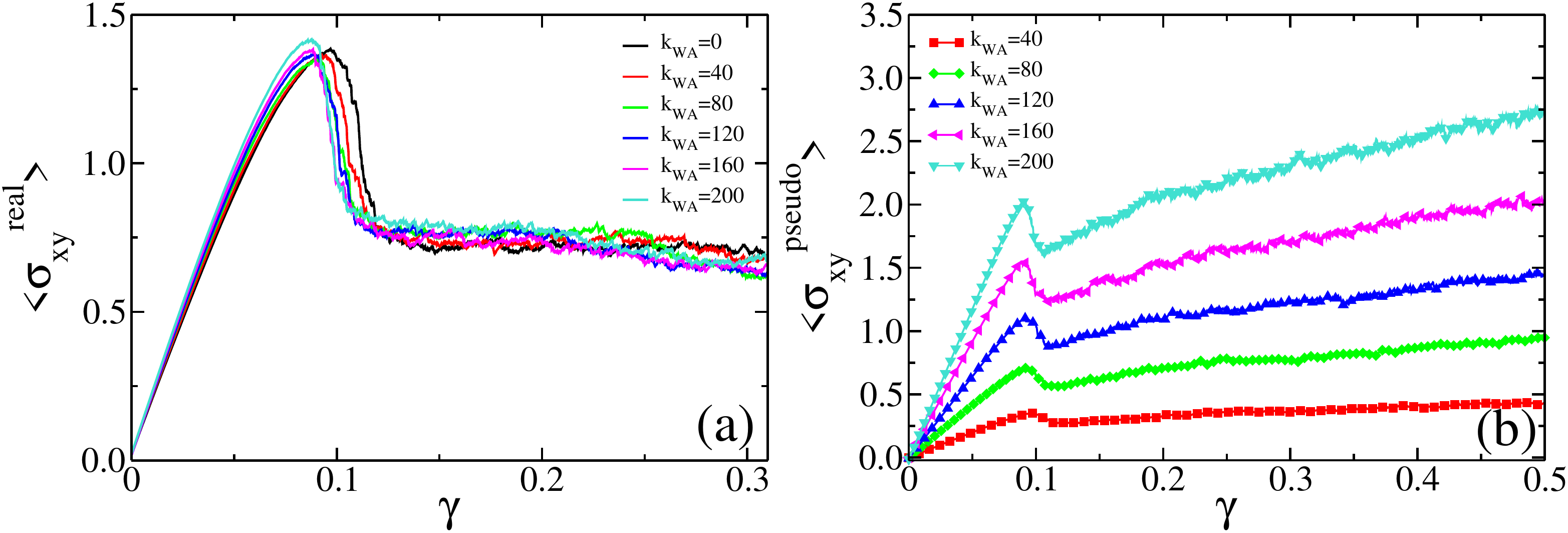}
    \caption{Real and pseudo contributions to the shear stress for $N=32\,000$, averaged over 20 samples. (a) $\langle\sigma^{\rm real}_{xy}\rangle$ vs.\ $\gamma$ for $k_{WA}=0$--$200$. (b) $\langle\sigma^{\rm pseudo}_{xy}\rangle$ vs.\ $\gamma$ for $k_{WA}=40$--$200$. The real part is nearly independent of $k$; the pseudo part grows with $k$ and increases with strain after the initial yield.}
    \label{supply_fig1}
\end{figure}

\begin{figure}[H]
   \centering
 \centering
      \includegraphics[width=1.0\linewidth]{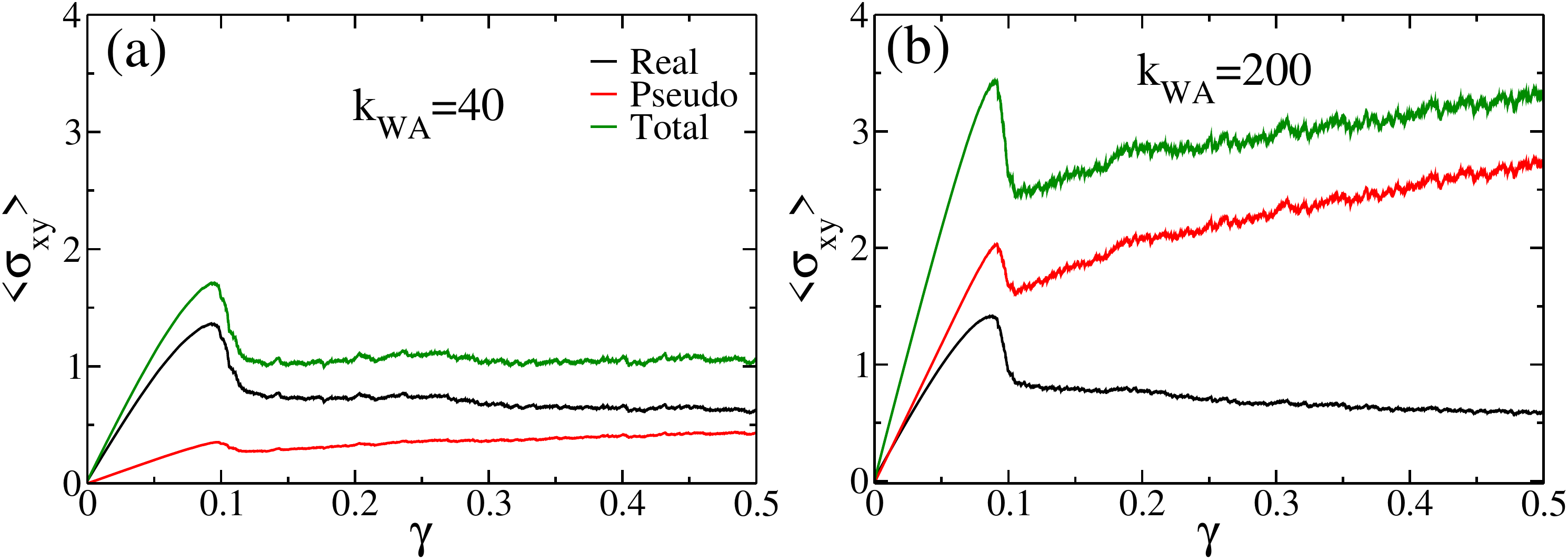}
    \caption{ System dependence of the real and pseudo contributions: Real (black), pseudo (red) and total (green) stress vs.\ $\gamma$ for (a) $k_{WA}=40$ and (b) $k_{WA}=200$ ($N=32\,000$, 20 samples). }
    \label{supply_fig2}
\end{figure}

\begin{figure}[H]
   \centering
 \centering
    \includegraphics[width=0.48\linewidth]{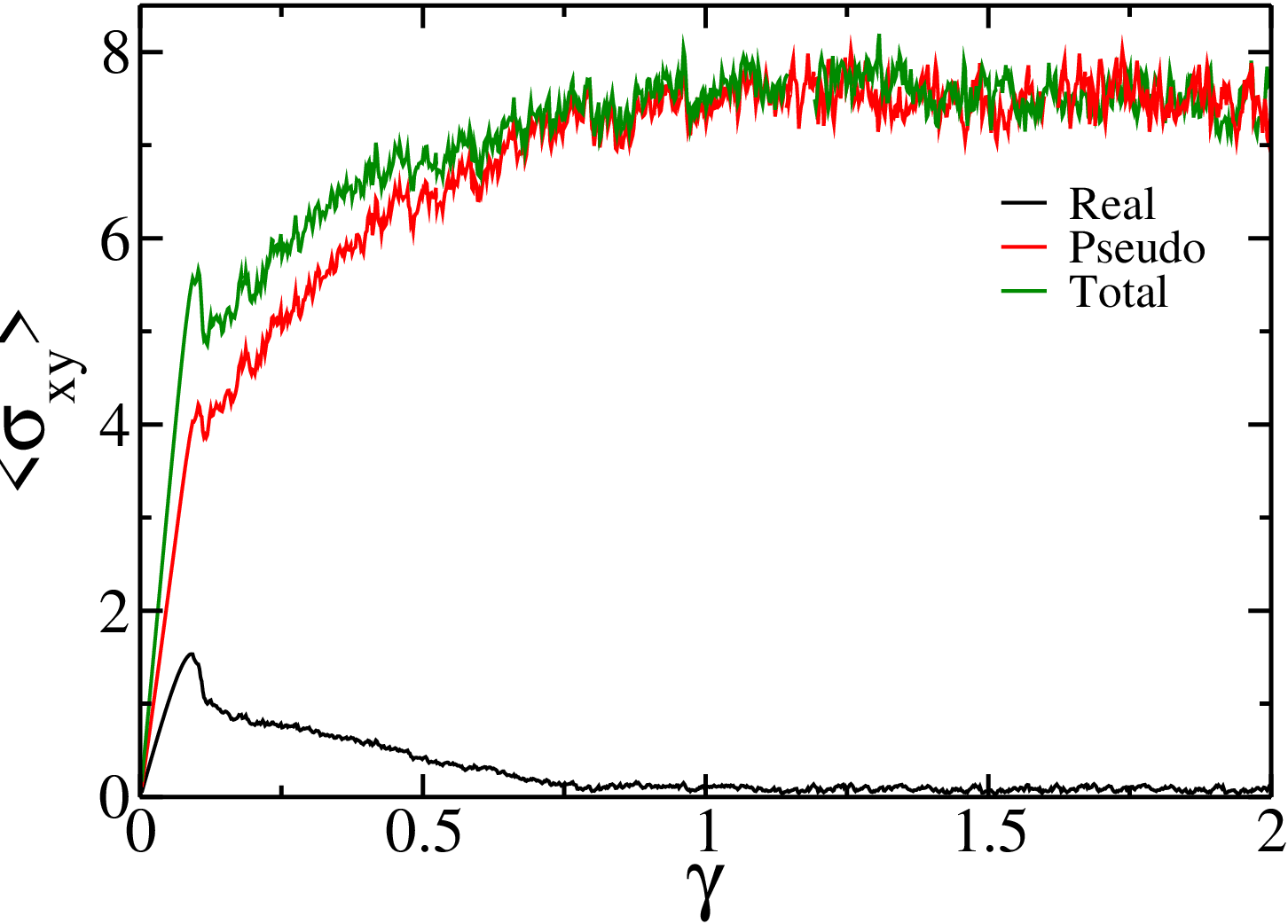}
    \caption{Total (green), real (black) and pseudo (red) shear stress vs.\ $\gamma$ up to $\gamma=2$ for $k_{WA}=160$ ($N=16\,000$, $E_{\rm IS}=-7.05$, 8 samples). The total stress hardens after the yield drop at $\gamma\approx0.1$ and saturates at $\sigma_{xy}\approx7.5$ for $\gamma\gtrsim1$, carried by the pseudo part.}
    \label{supply_fig3}
\end{figure}

Figure~\ref{supply_fig1} separates the stress into its real and pseudo contributions, $\sigma_{xy}=\sigma^{\rm real}_{xy}+\sigma^{\rm pseudo}_{xy}$. The real contribution is almost independent of $k$ [Fig.~\ref{supply_fig1}(a)]: it rises elastically, peaks near $\gamma\approx0.09$ and after a drop softens slowly. The pseudo contribution [Fig.~\ref{supply_fig1}(b)] grows with $k$ in the elastic regime and shows a small overshoot at the same strain. Unlike the real part, however, it then increases steadily with strain, with a slope that grows with $k$. The two trends compensate at small $k$ and not at large $k$ (Fig.~\ref{supply_fig2}). For $k_{WA}=40$ ($\rho_{k}=0.0015$), the total stress after yielding reaches a steady state value. For $k_{WA}=200$ ($\rho_{k}=0.0075$), the pseudo part dominates: after the drop at $\gamma\approx0.1$ the total and the pseudo stress rise while the real part keeps softening. The rise in stress is due to strain hardening, and it comes from the pseudo-bond contribution. 
Thus permanent pseudo bonds form a load bearing network that keeps stretching under strain after the real structure has yielded and begun to flow. This resembles polymer glasses, where strain hardening is attributed to the finite extensibility of the chain network and is absent in metallic glasses, whose stress overshoot is followed by flow or softening [7--9]. The $k=0$, Kob Andersen mixture behaves like the latter whereas the pseudo neighbour systems where the pseudo bonds add a network like term behave like the former. 
To test how far the strain hardening extends, we sheared a system with $N=16\,000$, $k=160$ ($\rho_{k}=0.012$) up to $\gamma=2$ (Fig.~\ref{supply_fig3}). After yielding at $\gamma\approx0.1$ the stress increases for a range of strain, showing strain hardening and then for higher values of strain the stress saturates to a steady state value. When we separate the stress into real and pseudo parts, we find that the pseudo part primarily contributes to the stress.

\SIsec{S4. Susceptibilities calculation}
We characterize yielding by the disconnected and connected susceptibilities, computed from stress--strain curves averaged over independent samples (Sec.~S3). The disconnected susceptibility is the variance of the stress,
\begin{equation}
\chi_{\rm dis}(\gamma)=N\left(\langle\sigma_{xy}^2\rangle-\langle\sigma_{xy}\rangle^2\right),
\end{equation}
and the connected susceptibility is the negative slope of the mean stress [4, 6],
\begin{equation}
\chi_{\rm con}(\gamma)=-\frac{d\langle\sigma_{xy}\rangle}{d\gamma}
\end{equation}
In the elastic regime $\chi_{\rm con}=-G$, with $G$ the shear modulus, and it is positive at stress drops. $\chi_{\rm con}^{P}$ and $\chi_{\rm dis}^{P}$ denote the maxima of $\chi_{\rm con}$ and $\chi_{\rm dis}$ near the yield strain.

\begin{figure}[H]
   \centering
 \centering
 \includegraphics[width=1.01\linewidth]{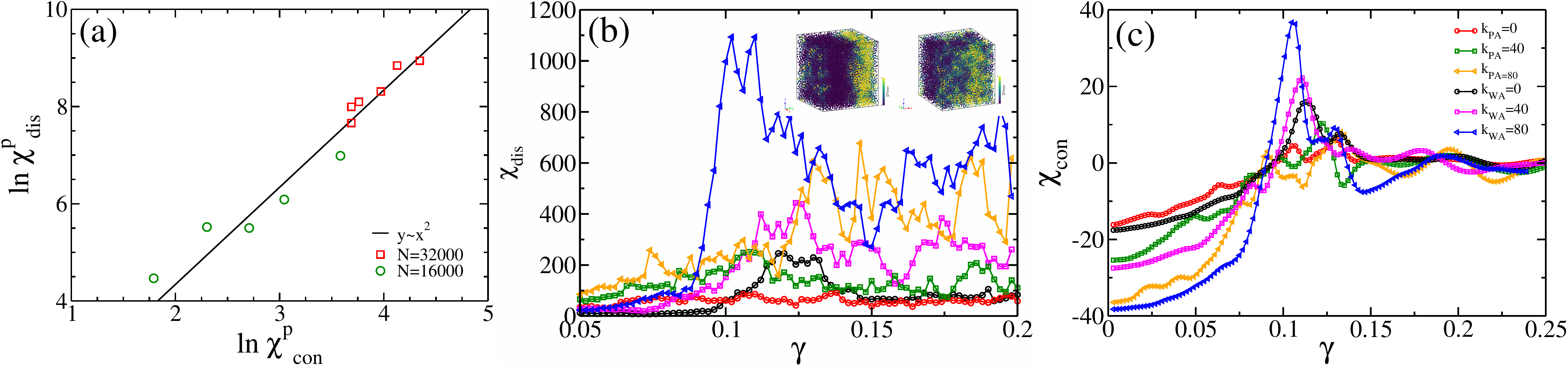}
    \caption{(a) Peak of the disconnected susceptibility, $\ln\chi_{\rm dis}^{P}$, vs.\ the peak of the connected susceptibility, $\ln\chi_{\rm con}^{P}$, for $k_{\rm WA}=0,40,80$ and $k_{\rm PA}=0,40,80$ at $N=16\,000$, and $k_{\rm WA}=0,40,80,120,160,200$ at $N=32\,000$; the line is $\chi^{P}_{\rm dis}\propto(\chi^{P}_{\rm con})^{2}$.
    (b)~Disconnected susceptibility $\chi_{\rm dis}(\gamma)$ for WA and PA systems at $k_{\rm WA}=0,40,80$ and $k_{\rm PA}=0,40,80$, $N=16\,000$. Inset: maps of plastic activity showing a shear band for WA (left) and diffuse deformation for PA (right). The WA system is annealed to $E_{\rm IS}=-7.01$ and the PA system is annealed at $T=0.425$ (KA system).
    (c)~Connected susceptibility $\chi_{\rm con}(\gamma)$ for the same systems as in (b).}
    \label{fig:chi}
\end{figure}

To quantify the nature of yielding, we plot the disconnected susceptibility $\chi_{\rm dis}$ [Fig.~\ref{fig:chi}(b)] and the connected susceptibility $\chi_{\rm con}$ [Fig.~\ref{fig:chi}(c)] for the well annealed (WA) and poorly annealed (PA) systems. For the well annealed systems, with an increase in pseudo neighbours, the peak of the susceptibilities increases and the distribution becomes narrower, suggesting an increase in brittleness of yielding with $k$. When we compare the susceptibilities at a fixed $k$, the yielding of the PA system is always more ductile. Between the poorly annealed systems, with an increase in $k$, there is a marginal increase in the peak height, but the distribution of $\chi_{\rm dis}$ is quite broad. Fig.~\ref{fig:chi}(a) shows the relation between the two peaks, $\chi^{P}_{\rm dis}\propto(\chi^{P}_{\rm con})^{2}$.

Both quantities are noisy because the strain step $\delta\gamma$ is small. We therefore first average the data over non-overlapping blocks of $n_w=20$ adjacent strain points, which gives block-averaged strains $\gamma_m$, stresses $\sigma_m$ and variances. This is sufficient for $\chi_{\rm dis}$. For $\chi_{\rm con}$, differentiating $\sigma_m$ directly would still amplify the noise, so we smooth the block-averaged stress with a penalized least-squares (Whittaker) smoother [10], i.e.\ we find the smooth curve $f_m$ that minimizes
\begin{equation}
\sum_m\left(\sigma_m-f_m\right)^2+\sum_m\lambda_m\left(f_{m-1}-2f_m+f_{m+1}\right)^2 ,
\end{equation}
where $\lambda_m$ sets the smoothing strength at block $m$. Since the stress is noisier in the flow regime, we use $\lambda_m=6.25$ for $\gamma<0.13$, increasing log-linearly to $625$ at $\gamma=0.15$ and constant beyond (on the block grid), for all systems. The connected susceptibility is then obtained from the central difference of the smoothed curve,
\begin{equation}
\chi_{\rm con}(\gamma_m)=-\frac{f_{m+1}-f_{m-1}}{\gamma_{m+1}-\gamma_{m-1}} 
\end{equation}

\SIsec{S5. Pseudo neighbour density and system size}

For an earlier study involving some of us [3], we know that to compare systems of different size (Appendix~A and Fig.~4 of the main text), we should keep the average pseudo neighbour density
\begin{equation}
\rho_k=\int_{r_c}^{L_{\max}}dL\,\mathcal{P}(L)\,\frac{k}{V-\frac{4}{3}\pi L^{3}}
\label{eq:rhok}
\end{equation}
fixed. We also need to keep the same distribution $\mathcal{P}(L)$ of the offsets $L_{ij}$ (uniform on $[r_c,L_{\max}]$, with $L_{\max}=4.0$). Here $V=L_{\rm box}^3=N/\rho$ and $\frac{4}{3}\pi L^3$ is the volume of the sphere of radius $L$ around a particle. Systems with the same $\rho_k$ and the same $\mathcal{P}(L)$ show similar dynamics ~[3]. For example, $k=80$ at $N=16\,000$ ($\rho_k=0.006$) corresponds to $k=160$ at $N=32\,000$ ($\rho_k=0.006$). Table~\ref{tab:rhok} lists the values of $k$ used for the three system sizes in the main text. Everything else (assignment of the pseudo neighbours, preparation of the parent glass and the AQS protocol) is as in Secs.~S1 and S3.

\begin{table}[H]\centering

\centering
\caption{Number of pseudo neighbours $k$ used for each system size to create systems with $\rho_k=0.006$ and $0.012$ using Eq.\ref{eq:rhok}}
\label{tab:rhok}
\begin{tabular}{cccc}
\hline
$N$ & $k$($\rho_k=0.006$) & $k$ ($\rho_k=0.012$)\\
\hline
4\,000   & 20 & 40\\
16\,000  & 80 & 160\\
32\,000  & 160 & 320\\
\hline
\end{tabular}
\end{table}

\Needspace{0.5\textheight}
\SIsec{S6. Heating Cooling curve and Specific Heat}

\begin{figure}[H]
   \centering
 \centering
    \includegraphics[width=0.5\linewidth]{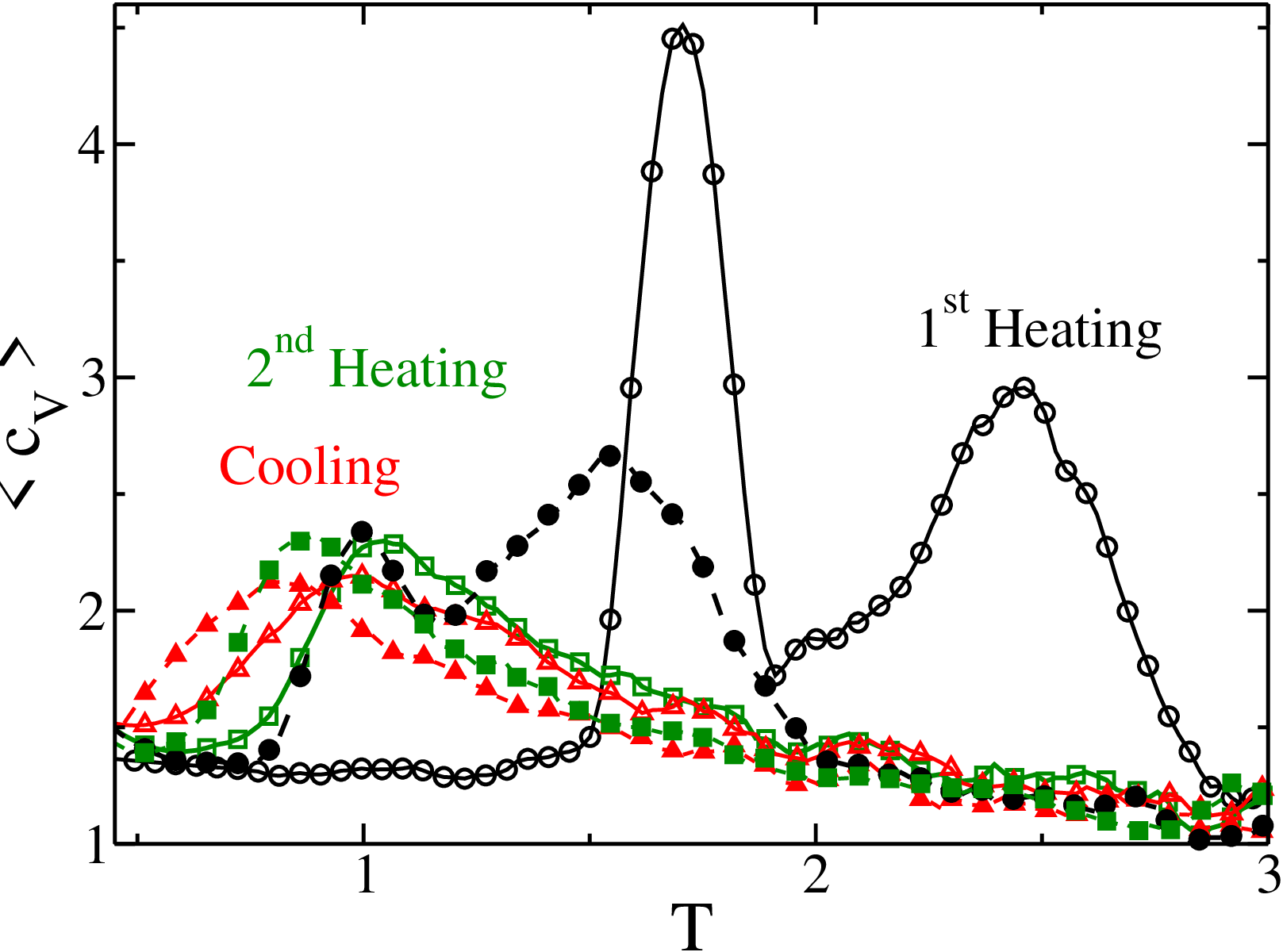}
    \caption{Specific heat of the pseudo neighbour model. Specific heat $\langle c_V\rangle = d\langle e\rangle/dT$ as a function of $T$
            for the first heating (black), cooling (red), and second heating (green), for $k_{WA}=160$ (open symbols, solid lines) and $k_{WA}=80$ (filled symbols, dashed lines). The first heating (circles) shows two peaks, suggesting a two-step devitrification, and the peaks shift to higher $T$ with increasing $k$, while the cooling (triangles) and second heating (squares) peaks are smaller and occur at lower $T$. Here we use $N=16\,000$, well annealed parent KA system at $E_{\mathrm{IS}}=-7.01$, and $|dT/dt|\approx2.2\times10^{-6}$.}
    \label{fig:SI_heat1}
\end{figure}

\begin{figure}[H]
   \centering
 \centering
    \includegraphics[width=0.5\linewidth]{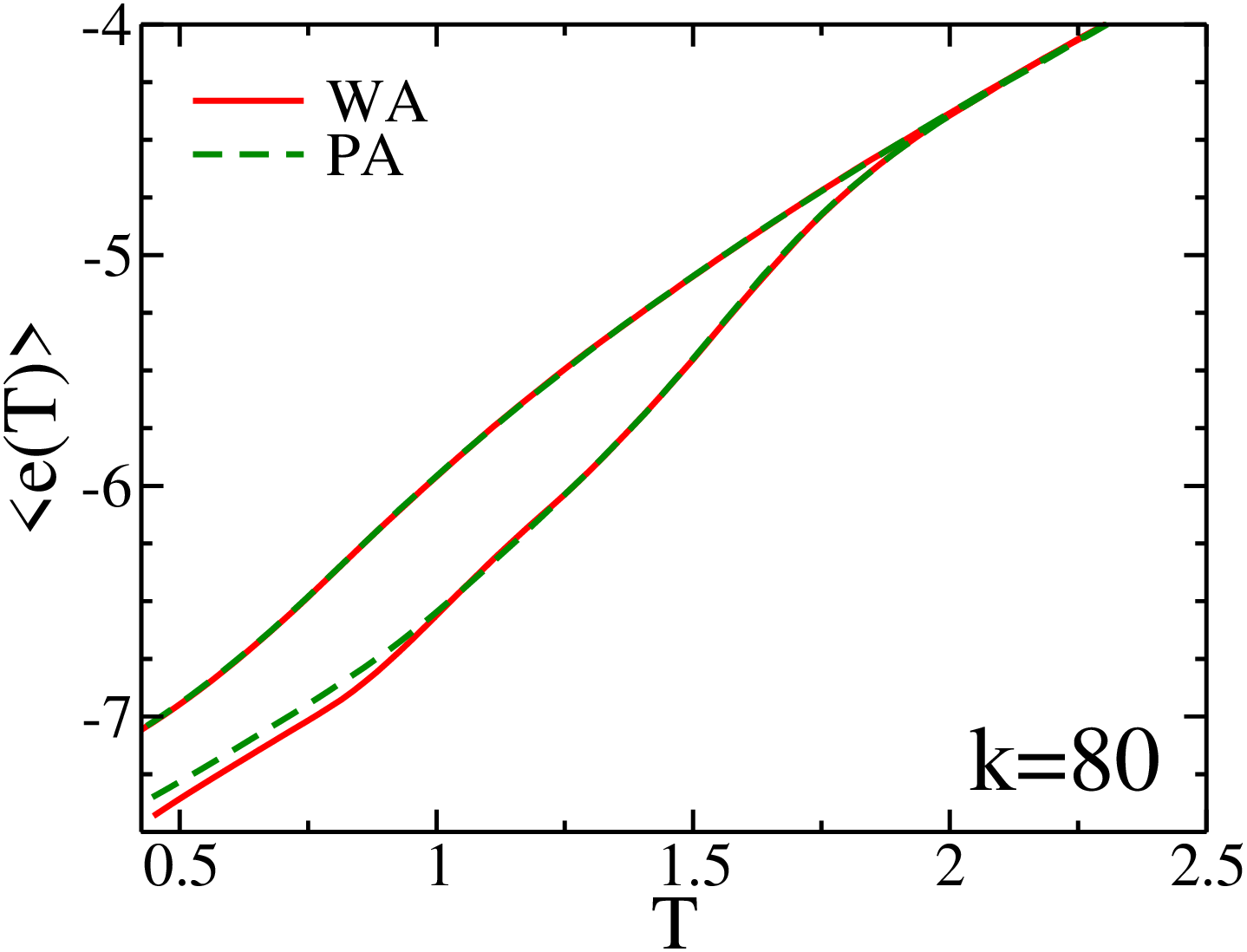}
    \caption{Heating cooling curves $\langle e(T)\rangle$ vs. T for well annealed $k_{WA}$ =80 and poorly annealed $k_{PA}$ = 80, for $N=16\,000$, $|dT/dt|\approx2.2\times10^{-6}$ }
    \label{fig:SI_heat2}
\end{figure}

\begin{figure}[H]
   \centering
 \centering
    \includegraphics[width=0.7\linewidth]{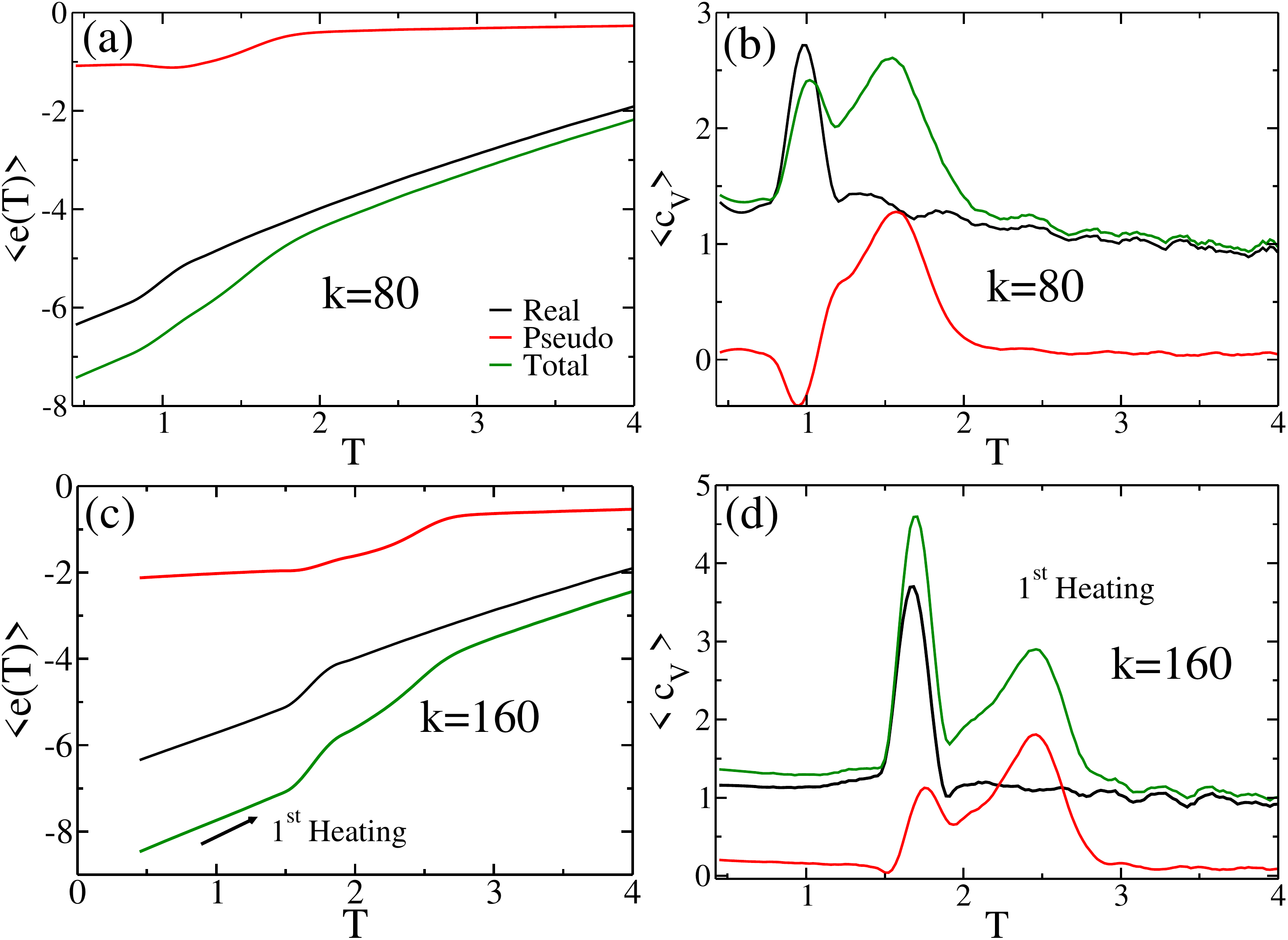}
    \caption{Real and pseudo contributions to the energy and the specific heat during the first heating for $k=80$ and $k=160$ ($N=16\,000$, well-annealed parent, $|dT/dt|\approx2.2\times10^{-6}$). (a)~Potential energy per particle $\langle e(T)\rangle$: real (black), pseudo (red) and total (green), with $\langle e\rangle^{\rm total}=\langle e\rangle^{\rm real}+\langle e\rangle^{\rm pseudo}$. (b)~Specific heat $\langle c_V\rangle=d\langle e\rangle/dT$ of the total (black), real (red) and pseudo (green) contributions. The first peak is dominated by the real interactions, whereas the second peak comes only from the pseudo interactions, i.e.\ breaking of the soft bonds.}
    \label{fig:SI_heat3}
\end{figure}

\clearpage
\begin{list}{[\arabic{sibib}]}{\usecounter{sibib}\setlength{\leftmargin}{2.6em}\setlength{\labelwidth}{2.3em}\setlength{\labelsep}{0.3em}\setlength{\itemsep}{1pt}\setlength{\parsep}{0pt}\setlength{\topsep}{0pt}}
\item W.~Kob and H.~C.~Andersen, Phys. Rev. E \textbf{51}, 4626 (1995).
\item U.~K.~Nandi, W.~Kob, and S.~Maitra Bhattacharyya, J. Chem. Phys. \textbf{154}, 094506 (2021).
\item E.~Anwar, U.~K.~Nandi, P.~Patel, S.~Kumawat, and S.~Maitra Bhattacharyya, J. Chem. Phys. \textbf{163}, 084510 (2025).
\item H.~Bhaumik, G.~Foffi, and S.~Sastry, Proc. Natl. Acad. Sci. U.S.A. \textbf{118}, e2100227118 (2021).
\item P.~Das, A.~D.~S.~Parmar, and S.~Sastry, J. Chem. Phys. \textbf{157}, 044501 (2022).
\item M.~Ozawa, L.~Berthier, G.~Biroli, A.~Rosso, and G.~Tarjus, Proc. Natl. Acad. Sci. U.S.A. \textbf{115}, 6656 (2018).
\item A.~Singh, V.~V.~Ginzburg, and A.~Zaccone, arXiv:2607.13734 (2026).
\item J.~Hem, C.~Crauste-Thibierge, T.~C.~Merlette, F.~Cl\'ement, D.~R.~Long, and S.~Ciliberto, Macromolecules \textbf{55}, 9168 (2022).
\item R.~S.~Hoy and M.~O.~Robbins, Phys. Rev. E \textbf{77}, 031801 (2008).
\item P.~H.~C.~Eilers, Anal. Chem. \textbf{75}, 3631 (2003).
\end{list}


\begin{thebibliography}{10}

\bibitem{Cavagna2009}
A.~Cavagna,
\newblock Phys. Rep. {\bf 476}, 51 (2009).

\bibitem{Angell1995}
C.~A. Angell,
\newblock Science {\bf 267}, 1924 (1995).

\bibitem{Debenedetti_book}
P.~G. Debenedetti,
\newblock {\em Metastable Liquids. Concepts and Principles} (Princeton Univ. Press, Princeton, 1996).

\bibitem{Debenedetti2001}
P.~G. Debenedetti and F.~H. Stillinger,
\newblock Nature {\bf 410}, 259 (2001).

\bibitem{Berthier2011}
L.~Berthier and G.~Biroli,
\newblock Rev. Mod. Phys. {\bf 83}, 587 (2011).

\bibitem{sastry_inherent_1998}
S.~Sastry, P.~G. Debenedetti, and F.~H. Stillinger,
\newblock Nature {\bf 393}, 554 (1998).

\bibitem{singh_ultrastable_2013}
S.~Singh, M.~D. Ediger, and J.~J. de~Pablo,
\newblock Nat. Mater. {\bf 12}, 139 (2013).

\bibitem{ediger_2017_JCP}
M.~D. Ediger,
\newblock J. Chem. Phys. {\bf 147}, 210901 (2017).

\bibitem{ediger_science_2007}
S.~F. Swallen {\em et~al.},
\newblock Science {\bf 315}, 353 (2007).

\bibitem{ultrastable_exp2}
E.~Le{\'o}n-Gutierrez, G.~Garcia, M.~Clavaguera-Mora, and J.~Rodr{\'\i}guez-Viejo,
\newblock Thermochimica acta {\bf 492}, 51 (2009).

\bibitem{ultrastable_exp3}
K.~L. Kearns {\em et~al.},
\newblock The Journal of Physical Chemistry B {\bf 112}, 4934 (2008).

\bibitem{ultrastable_exp4}
K.~L. Kearns, S.~F. Swallen, M.~Ediger, T.~Wu, and L.~Yu,
\newblock The Journal of chemical physics {\bf 127} (2007).

\bibitem{Pablo_2011}
S.~Singh and J.~J. de~Pablo,
\newblock The Journal of Chemical Physics {\bf 134}, 194903 (2011).

\bibitem{Berthier_pinned_2014}
G.~M. Hocky, L.~Berthier, and D.~R. Reichman,
\newblock J. Chem. Phys. {\bf 141}, 224503 (2014).

\bibitem{Berthier_PRL_2017}
L.~Berthier, P.~Charbonneau, E.~Flenner, and F.~Zamponi,
\newblock Phys. Rev. Lett. {\bf 119}, 188002 (2017).

\bibitem{Edan_PRE_2019}
G.~Kapteijns, W.~Ji, C.~Brito, M.~Wyart, and E.~Lerner,
\newblock Phys. Rev. E {\bf 99}, 012106 (2019).

\bibitem{Tanaka_PRL_2021}
T.~Yanagishima, J.~Russo, R.~P.~A. Dullens, and H.~Tanaka,
\newblock Phys. Rev. Lett. {\bf 127}, 215501 (2021).

\bibitem{Russo_PRL_2025}
F.~Leoni, J.~Russo, F.~Sciortino, and T.~Yanagishima,
\newblock Phys. Rev. Lett. {\bf 134}, 128201 (2025).

\bibitem{ozawa_tarjus_pnas_2018}
M.~Ozawa, L.~Berthier, G.~Biroli, A.~Rosso, and G.~Tarjus,
\newblock Proc. Natl. Acad. Sci. USA {\bf 115}, 6656 (2018).

\bibitem{misaki_review_2026}
F.~Leoni, M.~Ozawa, J.~Russo, T.~Yanagishima, and A.~Ninarello,
\newblock J. Chem. Phys. {\bf 165}, 031001 (2026).

\bibitem{misaki_nat_2023}
M.~Ozawa, Y.~Iwashita, W.~Kob, and F.~Zamponi,
\newblock Nat. Commun. {\bf 14}, 113 (2023).

\bibitem{Anshul_berthier_PRL_2020}
A.~D.~S. Parmar, M.~Ozawa, and L.~Berthier,
\newblock Phys. Rev. Lett. {\bf 125}, 085505 (2020).

\bibitem{Berthier_JCP_2023}
C.~Herrero, M.~D. Ediger, and L.~Berthier,
\newblock J. Chem. Phys. {\bf 159}, 114504 (2023).

\bibitem{Berthier_PNAS_2023}
C.~Herrero, C.~Scalliet, M.~D. Ediger, and L.~Berthier,
\newblock Proc. Natl. Acad. Sci. USA {\bf 120}, e2220824120 (2023).

\bibitem{samarjit_parasi_SW_EPL_2014}
R.~Guti'errez, S.~Karmakar, Y.~G. Pollack, and I.~Procaccia,
\newblock Europhys. Lett. {\bf 111} (2014).

\bibitem{berthier_EPL_2017}
C.~J. Fullerton and L.~Berthier,
\newblock Europhys. Lett. {\bf 119}, 36003 (2017).

\bibitem{srikant_goswami_yielding_2025}
Y.~Goswami, G.~V. Shivashankar, and S.~Sastry,
\newblock Nat. Phys. {\bf 21}, 817 (2025).

\bibitem{sharma_samarjit_activity_2025}
R.~Sharma and S.~Karmakar,
\newblock Nat. Phys. {\bf 21}, 253 (2025).

\bibitem{priya_samarjit_2025}
R.~Priya and S.~Karmakar,
\newblock Phys. Rev. E {\bf 112}, 035414 (2025).

\bibitem{srikant_foffi_2013}
D.~Fiocco, G.~Foffi, and S.~Sastry,
\newblock Phys. Rev. E {\bf 88}, 020301(R) (2013).

\bibitem{srikant_cyclic_2017}
P.~Leishangthem, A.~D.~S. Parmar, and S.~Sastry,
\newblock Nat. Commun. {\bf 8}, 14653 (2017).

\bibitem{srikant_anshul_2019_PRX}
A.~D.~S. Parmar, S.~Kumar, and S.~Sastry,
\newblock Phys. Rev. X {\bf 9}, 021018 (2019).

\bibitem{srikant_himangsu_pnas_2021}
H.~Bhaumik, G.~Foffi, and S.~Sastry,
\newblock Proc. Natl. Acad. Sci. USA {\bf 118}, e2100227118 (2021).

\bibitem{Pallabi_srikant_2022}
P.~Das, A.~D.~S. Parmar, and S.~Sastry,
\newblock J. Chem. Phys. {\bf 157}, 044501 (2022).

\bibitem{maity_fatigue_2026}
S.~Maity, H.~Bhaumik, S.~Athani, and S.~Sastry,
\newblock Nat. Phys. {\bf 22}, 402 (2026).

\bibitem{vishnu_samarjit_2023}
V.~V. Krishnan, K.~Ramola, and S.~Karmakar,
\newblock Phys. Rev. Appl. {\bf 19}, 024004 (2023).

\bibitem{Bhanu_samarjit_PRL_2019}
B.~P. Bhowmik, P.~Chaudhuri, and S.~Karmakar,
\newblock Phys. Rev. Lett. {\bf 123}, 185501 (2019).

\bibitem{Bhanu_samarjit_PRL_2025}
A.~Mutneja, B.~P. Bhowmik, and S.~Karmakar,
\newblock Phys. Rev. Lett. {\bf 135}, 198201 (2025).

\bibitem{Bhanu_samarjit_comPhy_2026}
A.~Mutneja, B.~P. Bhowmik, and S.~Karmakar,
\newblock Comm. Phys. {\bf 9}, 224 (2026).

\bibitem{ujjwal_mean_field}
U.~K. Nandi, W.~Kob, and S.~Maitra~Bhattacharyya,
\newblock J. Chem. Phys. {\bf 154}, 094506 (2021).

\bibitem{mari_kurchan}
R.~Mari and J.~Kurchan,
\newblock J. Chem. Phys. {\bf 135}, 124504 (2011).

\bibitem{walter_original_pinning}
M.~Ozawa, W.~Kob, A.~Ikeda, and K.~Miyazaki,
\newblock Proc. Natl. Acad. Sci. U.S.A. {\bf 112}, 6914 (2015).

\bibitem{walter_anh}
M.~Ozawa, A.~Ikeda, K.~Miyazaki, and W.~Kob,
\newblock Phys. Rev. Lett. {\bf 121}, 205501 (2018).

\bibitem{Biroli_phase_diagram}
C.~Cammarota and G.~Biroli,
\newblock Proc. Natl. Acad. Sci. U.S.A. {\bf 109}, 8850 (2012).

\bibitem{smarajit_chandan_dasgupta_original_pinning}
S.~Chakrabarty, S.~Karmakar, and C.~Dasgupta,
\newblock Sci. Rep. {\bf 5}, 12577 (2015).

\bibitem{ujjwal_thermodynamics}
U.~K. Nandi {\em et~al.},
\newblock J. Chem. Phys. {\bf 156}, 014503 (2022).

\bibitem{Ehtesham2}
E.~Anwar, U.~K. Nandi, P.~Patel, S.~Kumawat, and S.~Maitra~Bhattacharyya,
\newblock J. Chem. Phys. {\bf 163}, 084510 (2025).

\bibitem{Kob_Andersen_1995}
W.~Kob and H.~C. Andersen,
\newblock Phys. Rev. E {\bf 51}, 4626 (1995).

\bibitem{note_model}
The modified Lennard Jones potential, $u^{\rm real}_{\alpha\beta}(r)=4\epsilon_{\alpha\beta}\left[(\sigma_{\alpha\beta}/r)^{12}-(\sigma_{\alpha\beta}/r)^{6}+c_0+c_2(r/\sigma_{\alpha\beta})^{2}\right]$ for $r<r_c=2.5\,\sigma_{\alpha\beta}$ and zero otherwise; $\sigma_{AA}=1$, $\sigma_{AB}=0.8$, $\sigma_{BB}=0.88$, $\epsilon_{AA}=1$, $\epsilon_{AB}=1.5$, $\epsilon_{BB}=0.5$. Lengths, energies and times are in units of $\sigma_{AA}$, $\epsilon_{AA}$ and $(m\sigma_{AA}^2/\epsilon_{AA})^{1/2}$, with $k_B=1$. The constants $c_0=4x_c^{-6}-7x_c^{-12}\approx0.01627$ and $c_2=6x_c^{-14}-3x_c^{-8}\approx-0.001950$, with $x_c=r_c/\sigma_{\alpha\beta}=2.5$, are fixed by requiring that the potential and its derivative vanish at $r_c$. Each particle $i$ is also assigned $k$ pseudo neighbors $j$ with $r_{ij}>r_c$ in the reference configuration, interacting through $u^{\rm pseudo}_{ij}(r_{ij})=u_{\alpha\beta}(r_{ij}-L_{ij})$
  $=4\epsilon_{\alpha\beta}\left[\left(\tfrac{\sigma_{\alpha\beta}}{r_{ij}-L_{ij}}\right)^{12}-\left(\tfrac{\sigma_{\alpha\beta}}{r_{ij}-L_{ij}}\right)^{6}+c_0+c_2\left(\tfrac{r_{ij}-L_{ij}}{\sigma_{\alpha\beta}}\right)^{2}\right]$, with a minimum near $r_{ij}\simeq L_{ij}+\sigma_{\alpha\beta}$. The offsets $L_{ij}$ are drawn from a uniform distribution on $[r_c,L_{\max}]$, with $L_{\max}=4.0\le L_{\rm box}/2-r_c$, and are stored permanently during the simulation with the symmetric pair lists. (for more details see Supplemental Information [50]).

\bibitem{SM}
See Supplementary Information for the model details, system preparation protocol, and additional figures.

\bibitem{note_bonds}
A pseudo pair $(i,j)$ where 'j' is the pseudo neighbour, is counted as a pseudo bond when $u^{\rm pseudo}_{ij}(r_{ij}) \ne 0$ , i.e. when $r_{ij}-L_{ij}\le r_c=2.5\sigma_{\alpha\beta}$. So the initial number of pseudo bond $I=\sum_i\sum_{j=1}^{k}\Theta[2.5\sigma_{\alpha\beta}-(r_{ij}-L_{ij})]$ is the number of such pairs counted over the pseudo neighbor lists of all particles.

\bibitem{note_P}
In the expression for $P(T)$, $\beta=1/T$, $u(r-L)$ is the shifted Lennard Jones potential and $\mathcal{P}(L)$ is the distribution of $L$. The factor $e^{-\beta u(r-L)}$ is the Boltzmann weight of a pseudo neighbor at distance $r>L$. The numerator integrates it over the interaction range $L<r<L+r_c$ and the denominator over the sphere $L<r<L_{\rm box}/2$ plus $\Delta V=L_{\rm box}^3(1-\pi/6)$, the volume of the cube outside that sphere, where the weight is one. For the binary mixture $P(T)=x_A^2P(T)_{AA}+2x_Ax_BP(T)_{AB}+x_B^2P(T)_{BB}$, with $x_\alpha$ the fraction of species $\alpha$ and $P_{\alpha\beta}$ evaluated with $u_{\alpha\beta}$. $P$ does not depend on $k$ \cite{ujjwal_mean_field}.

\bibitem{Singh2026}
A.~Singh, V.~V. Ginzburg, and A.~Zaccone, 2026, 2607.13734,
\newblock arXiv:2607.13734 (2026).

\bibitem{strain_hardening_macro}
J.~Hem {\em et~al.},
\newblock Macromolecules {\bf 55}, 9168 (2022).

\end{thebibliography}
\end{document}